\documentclass[trackchanges, twocolumn, onecolappendix]{aastex701}

\usepackage{amsmath,amssymb,amsfonts}
\usepackage{mathrsfs}
\usepackage{booktabs}

\newcommand{\surfacecell}[4]{%
  \mbox{#1\quad $#2;(#3)\quad #4\sigma$}%
}

\begin{document}

\title{Quantifying Geological and Environmental Associations in Europa’s Near-Infrared Spectrum}

\author[orcid=0000-0002-1451-6492]{Gideon Yoffe}
\affiliation{Division of Geological and Planetary Sciences, California Institute of Technology, Pasadena, CA 91125, USA}
\affiliation{SETI Institute, Mountain View, CA 94043, USA}
\email{yoffegid@caltech.edu}
\makeatletter
\gdef\@@email{yoffegid@caltech.edu}
\makeatother

\author[orcid=0000-0003-2279-4131]{Jonathan I. Lunine}
\affiliation{Division of Geological and Planetary Sciences, California Institute of Technology, Pasadena, CA 91125, USA}
\affiliation{Jet Propulsion Laboratory, California Institute of Technology, Pasadena, CA 91109, USA}
\email{jonathan.i.lunine@jpl.nasa.gov}

\begin{abstract}

Europa's icy surface provides a potential record of exchange with its underlying ocean. Interpreting this record requires distinguishing subsurface supply from the effects of irradiation and local surface conditions. We develop a quantitative framework that recovers the dominant spectral variability and its spatial distribution directly from observations and quantifies its associations with independently mapped geology and surface properties. We apply it to James Webb Space Telescope observations of Europa's surface, examining water-ice bands sensitive to the ice's physical state and CO$_2$ bands tracing material potentially supplied from the interior. We find that spectral bands differ in their associations with geology and surface properties, and that these associations vary by region. In the leading hemisphere, water-ice bands distinguish geologically disrupted chaos terrain from surrounding regions, but follow broader contrasts in surface reflectivity as darker, irradiated trailing terrain comes into view. CO$_2$ variability is expressed most strongly through three localized absorption maxima that partially overlap leading-hemisphere chaos terrain. Where independent thermophysical measurements exist, an enhanced CO$_2$ absorption feature, whose shape is consistent with an adsorbed phase, shows a stronger association with regions of low thermal inertia than with chaos terrain. This is consistent with porous ice providing more surface area for adsorption. Together, our results suggest that CO$_2$ band strengths and shapes reflect both abundance and regolith microphysics, limiting their interpretation as unique indicators of subsurface supply. The regional associations help distinguish geological and environmental contributions to surface spectra, informing inferences about Europa's ocean and potential habitability.

\end{abstract}


\section{Introduction} 

\textcolor{black}{Reflectance spectroscopy is one of the principal tools for studying planetary surfaces in the Solar System. However, inferring surface composition from these spectra alone is inherently non-unique. The observed spectrum reflects the nonlinear interplay of absorption and scattering, which depends jointly on composition and the microphysical and thermal properties of the loose surface material \citep[regolith; e.g.,][]{hapke2012theory,hansen2004amorphous,stephan2021vis}. Different combinations of surface properties can produce similar spectral features, while a single process can affect several bands in different ways. To distinguish among these possibilities, a common approach is to fit observed spectra with models of candidate materials and their mixtures, or with parameterized band profiles. These fits constrain surface composition and physical conditions, helping interpret the processes that have modified the surface. Although physically informative, these approaches may not capture spectral variability outside the adopted model.}

\textcolor{black}{This challenge is particularly consequential for Europa, an ice-covered moon of Jupiter whose subsurface ocean makes it one of the most compelling candidate habitats beyond Earth \citep{chyba2002europa}. Its geologically young surface may preserve material exchanged with the underlying ocean, thereby providing an indirect record of the ocean's composition and potential habitability \citep{pappalardo2004origin,becker2024exploring}. Yet that record is continually modified by processes within the ice shell and at the surface. Endogenic resurfacing and possible subsurface exchange coexist with exogenic irradiation, sputtering, thermal cycling, and regolith evolution, altering both the abundances and spectral expression of surface constituents \citep[e.g.,][]{nordheim2018preservation,becker2024exploring, pavlov2024radiolytic, yoffe2025fluorescent}. Understanding these modifications is essential for assessing what the observed surface composition can reveal about the underlying ocean.}

\textcolor{black}{Such competing influences are particularly evident in the contrast between Europa's leading and trailing hemispheres, which face forward and backward along its orbit, respectively. The trailing hemisphere is preferentially bombarded by Jupiter's corotating magnetospheric plasma, with lower-energy electrons depositing most of their energy near the surface in a lens-shaped region at low latitudes \citep{paranicas2009europa}. These low-latitude terrains have the lowest Bond albedo on Europa, reflecting the smallest fraction of incident solar energy, likely partly because of their enrichment in radiolytically produced hydrated sulfur-bearing material \citep{carlson2005distribution,hayes2025insights}. The leading hemisphere, by contrast, receives fewer, more penetrating electrons and exhibits a weaker surficial radiolytic signature \citep{nordheim2018preservation, yoffe2026geant4}. Its prominent morphological features include chaos terrains, where pre-existing ice has been broken into irregular blocks surrounded by disrupted material. These terrains form a patchwork of brighter and darker areas, with recognizable remnants of the older surface embedded in surroundings ranging from smooth to rugged \citep{leonard2024global}. Localized signatures of irradiated sodium chloride \citep[NaCl;][]{trumbo2019sodium} and carbon dioxide \citep[CO$_2$;][]{trumbo2023distribution,villanueva2023endogenous} within these terrains suggest that resurfacing or subsurface exchange influences their composition, although neither species uniquely identifies its source.}

\textcolor{black}{Near-infrared reflectance spectra provide a spatially resolved record of these competing influences. These spectra are dominated by the absorption bands and reflectance features of H$_2$O ice, with additional absorption from CO$_2$, radiolytically produced H$_2$O$_2$, hydrated sulfuric acid, and potentially hydrated salts \citep{carlson2005distribution,dalton2007linear,wu2024europa}. CO$_2$ provides a complementary tracer: James Webb Space Telescope (JWST) observations have resolved distinct components near 4.25 and 4.27~$\mu$m and identified localized absorption maxima in the leading-hemisphere portions of the chaos regions Tara, Powys, and Annwn Regiones, together with anomalous H$_2$O-ice spectral features \citep{trumbo2023distribution,villanueva2023endogenous,goldberg2025investigating,yoffe2026spectral}. Although the relatively young geological age of chaos terrain suggests recent resurfacing \citep{nimmo2009geodynamics}, whether these spectral associations reflect subsurface supply or local conditions governing volatile retention and spectral expression remains uncertain.}


\textcolor{black}{Here, we introduce a quantitative framework for associating Europa's spatial--spectral variability with independently mapped geology and surface properties. Building on a recently introduced spectral factorization approach \cite{yoffe2026spectral}, we apply singular value decomposition (SVD) to seven spectral bands in JWST/NIRSpec observations spanning Europa's surface. This allows the dominant patterns of variability in spectral strength and shape, together with their spatial distributions, to emerge directly from the observations. We compare the recovered spatial modes quantitatively with independently mapped geological units and Bond albedo, accounting for overlapping spatial patterns and measurement uncertainties. Repeating the analysis across combinations of viewing geometries tests whether the spectral shapes and their surface associations persist across different surface environments. Where thermal-inertia maps are available, we compare them with measured CO$_2$ absorption depths. Together, these comparisons help distinguish geological associations from broader environmental influences---a necessary step toward assessing what Europa's surface spectra can reveal about its subsurface composition and potential habitability.}

\section{Spatial--spectral variability on Europa} 
\label{sec:spatial_spectral_decomposition}

\subsection{Data description}
\label{sec:data_description}

\begin{figure*}[t!]
\centering
\includegraphics[width=\textwidth,keepaspectratio]{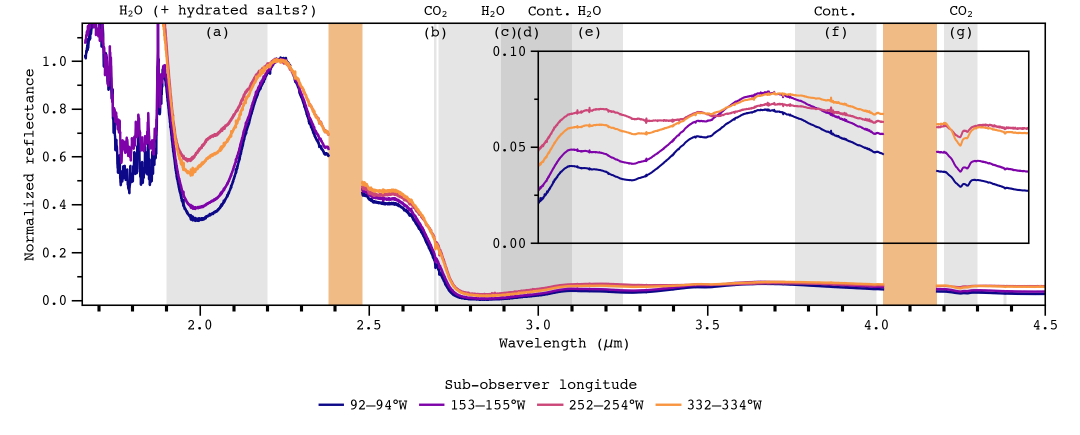}
\caption{Normalized, disk-integrated reflectance spectra of Europa obtained with JWST/NIRSpec G235H/F170LP and G395H/F290LP at four observing geometries. The inset shows the 3.0--4.45 $\mu$m region independently peak-normalized. Gray shaded intervals indicate the regions analyzed, while the orange intervals mark the wavelength gaps between the NRS1 and NRS2 detectors: (a) the 2 $\mu$m H$_2$O band, (b) the 2.7 $\mu$m CO$_2$ feature, (c) the 3 $\mu$m H$_2$O band, (d) broadband continuum feature I (Continuum~I), (e) the 3.1 $\mu$m H$_2$O Fresnel peak, (f) broadband continuum feature II (Continuum~II), and (g) the 4.25 $\mu$m CO$_2$ absorption complex. Labels above the panel identify the molecular bands and continuum regions.}
\label{fig:disk_integrated_spectra}
\end{figure*}

We analyze spatially resolved observations of Europa obtained with the JWST/NIRSpec integral-field unit (IFU) across four viewing geometries. The IFU provides a spectrum at each spatial pixel (spaxel). The four views are centered near longitudes 94$^\circ$W (leading hemisphere), 155$^\circ$W (anti-Jovian, facing away from Jupiter), 334$^\circ$W (sub-Jovian, facing Jupiter), and 254$^\circ$W (trailing hemisphere). We use the active G235H/F170LP and G395H/F290LP data products common to these geometries (Figure~\ref{fig:disk_integrated_spectra}); details of the reduction, readout-group selection, navigation correction, and reflectance calibration are given in Appendix~\ref{app:data}. An additional view near $38^\circ$W recovered a principal spectral
shape consistent with those observed at $94^\circ$W, $155^\circ$W, and $334^\circ$W, without extending the sampled surface environments. We retained it as an independent validation observation but excluded it from the primary analysis.

From G235H/F170LP, we analyze the broad $2~\mu$m H$_2$O absorption band, the narrow CO$_2$ combination band near 2.7~$\mu$m, and the short-wavelength wing of the 3~$\mu$m H$_2$O fundamental. From G395H/F290LP, we analyze the 3.1~$\mu$m H$_2$O Fresnel peak, the CO$_2$ $\nu_3$ absorption complex near 4.25~$\mu$m, and two continuum bands bracketing the broad 3.6~$\mu$m H$_2$O reflectance maximum (referred to hereafter as Continuum~I and II, respectively).
We analyze a broad suite of H$_2$O-ice bands because they are not interchangeable tracers of a single surface property, but instead possess different sensitivities to properties such as grain size, porosity, embedded impurities, and ice phase \citep[e.g.,][]{hansen2004amorphous, cartwright2025jwst}. Their joint behavior may help distinguish process-linked spatial patterns that would otherwise remain degenerate in any individual band, especially across different surface processes.

For each band and observing geometry, the spectral data cube was converted into a spaxel-by-wavelength matrix, with rows corresponding to valid on-disk spaxels and columns to wavelength samples within the selected spectral band. Before decomposition, the CO$_2$ spectra were continuum-rectified by dividing each spectrum by a continuum fitted outside the absorption band (Appendix~\ref{app:data}), while the broader H$_2$O and continuum-sensitive bands were analyzed over their native bandpasses. These matrices are then analyzed using the multi-geometry spatial--spectral decomposition described below.

\subsection{Spectral factorization}
\label{sec:spectral_spatial_decomposition}

\begin{figure*}[t!]
\centering
\includegraphics[width=\textwidth,keepaspectratio]{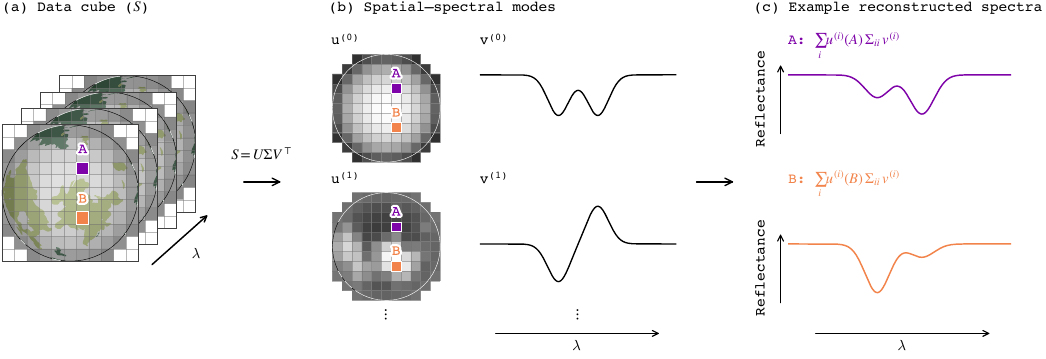}
\caption{Illustration of the spatial--spectral decomposition applied to each spectral band. (a) The IFU data cube is represented as a spaxel-by-wavelength matrix, $S$, with mapped chaos units shown for spatial context \citep{leonard2024global}. (b) Singular value decomposition, $S=U\Sigma V^\top$, separates the dominant variability into spatial modes, $u^{(i)}$, and corresponding principal spectra, $v^{(i)}$, with the diagonal singular values, $\Sigma_{ii}$, setting the contribution of each component to $S$. (c) Example reconstructed spectra at surface locations A and B, obtained from the weighted sum of the retained components, $\sum_i u^{(i)}\Sigma_{ii}v^{(i)}$.}
\label{fig:decomposition_schematic}
\end{figure*}

\textcolor{black}{We describe the spatial and spectral variability of each band using a recently introduced spectral factorization framework \citep{yoffe2026spectral} (Figure~\ref{fig:decomposition_schematic}). We analyze all $2^4-1=15$ combinations of the four observing geometries: four individual views, six pairs, four triples, and the complete set. Each combination, referred to as a \emph{geometry stack}, is decomposed jointly to examine how the recovered variability depends on the sampled surface environments.}
For spectral band $b$ and geometry stack $g$, the reduced data from each included geometry $j$ form a matrix $S_{b,g,j}\in\mathbb{R}^{m_j\times n}$, with $m_j$ spaxels and $n$ wavelength samples. The matrices from the $N$ included geometries are stacked along the spatial axis and decomposed jointly:
\begin{equation}
\mathcal{S}_{b,g}
\equiv
\begin{bmatrix}
S_{b,g,1}\\
\vdots\\
S_{b,g,N}
\end{bmatrix}
=
\begin{bmatrix}
U_{b,g,1}\\
\vdots\\
U_{b,g,N}
\end{bmatrix}
\Sigma_{b,g} V_{b,g}^{\mathsf{T}} .
\label{eq:multi_geometry_svd}
\end{equation}
For clarity, we suppress the subscripts $b,g$ throughout the remainder of the paper; unless stated otherwise, all quantities refer to a fixed spectral band and geometry stack.

The columns of $V$ are the \emph{principal spectra}, an orthonormal set of spectral shapes ordered by their contribution to the stacked data. The blocks $U$ contain the corresponding \emph{spatial modes}, describing how each principal spectrum is expressed across the spaxels. The diagonal entries of $\Sigma$, denoted $\sigma_i$, set the amplitude of each component; equivalently, $\sigma_i^2$ is its captured spatial--spectral power. Retaining the dominant components gives the optimal low-rank approximation to $\mathcal{S}$ in the least-squares sense. These components are determined by the analyzed data without imposing spectral templates or prescribed surface processes, so their spectral shapes and spatial patterns can change with the geometries included in the stack. We interpret the resulting mode hierarchy following Yoffe and Shahaf~\citep{yoffe2026spectral}.

The zeroth principal spectrum, $v^{(0)}$, with its corresponding spatial mode, $u^{(0)}$, primarily captures the mean spectral shape of the band modulated by a spatial scaling factor. The first principal spectrum, $v^{(1)}$ with spatial mode $u^{(1)}$, captures the greatest coherent change in spectral shape across the observed surface. \textcolor{black}{In previous work, components beyond the zeroth and first modes were shown to be dominated by NIRSpec--IFU subsampling systematics and were excluded from the analysis \citep{yoffe2026spectral}. We likewise retain only the two dominant components, provided they remain stable under conservative propagation of measurement uncertainties (see Appendix~\ref{app:data}). The first component of the 2.7~$\mu$m CO$_2$ band fails this stability criterion in the trailing-hemisphere view and is excluded.}

The zeroth spatial mode contains, by construction, all multiplicative contributions that scale the band without changing its spectral shape. We expect the dominant such contribution to be photometric, varying with phase angle, incidence, and emission geometry. Under this assumption, we fit $\log u^{(0)}$ with a linear function of these parameters and subtract the fitted term, $P$, to isolate residual structure associated with the surface. The residual, denoted $u^{(0)}-P$, retains spatial variability not explained by this empirical photometric model. Across the analyzed bands and geometry combinations, the fitted component accounts for 62\%--93\% of the zeroth-mode variance. The fitting procedure is described in Appendix~\ref{app:u0_photometric_fit}.

\section{Mapped surface processes on Europa}
\label{sec:surface_maps}

We compare the spectral variability with maps of geologic terrain and Bond albedo to assess its relationship to resurfacing and subsequent surface modification (Figure~\ref{fig:process_maps}). These references are complementary but not independent: the geologic maps identify morphologically distinct terrains, whereas Bond albedo traces continuous surface-state variations that extend across and beyond those units. Their shared spatial structure requires a controlled comparison to determine which field carries the stronger distinct association.

\subsection{Global geologic mapping of Europa}

We use the global geologic map of Europa \citep{leonard2024global}, which classifies surface units based on morphology, relative brightness, texture, and crosscutting relations. We focus on chaos terrains, defined as regions where pre-existing surface materials have been fractured into irregular blocks. 
\textcolor{black}{We retain the two chaos-material units that form the largest coherent structures at NIRSpec--IFU-resolved scales: mottled chaos material (\texttt{chm}; Figure~\ref{fig:process_maps}a), characterized by patchy brightness on scales of tens of kilometers, and low-relative-brightness chaos material (\texttt{chl}; Figure~\ref{fig:process_maps}b), characterized by comparatively uniform low brightness.}

\textcolor{black}{Other relevant processes lack sufficiently constrained global maps at the IFU scale. Irradiation patterns are model-dependent \citep[e.g.,][]{paranicas2009europa}, while the surface temperature cycle depends on albedo and thermal inertia---a measure of resistance to temperature changes that reflects regolith properties such as porosity and contact between grains---which remains only partially mapped \citep{thelen2024subsurface,lange2026thermophysical,howes2026thermal}. We treat irradiation as an interpretive hypothesis and quantitatively examine thermal inertia in a separate regional comparison with CO$_2$ absorption depth, where measurements of thermal inertia are available.}

\subsection{Bond albedo as a surface-state map}
\label{sec:bond_albedo_map}

\begin{figure}[t!]
\centering
\rotatebox[origin=c]{0}{\includegraphics[width=\linewidth,keepaspectratio]{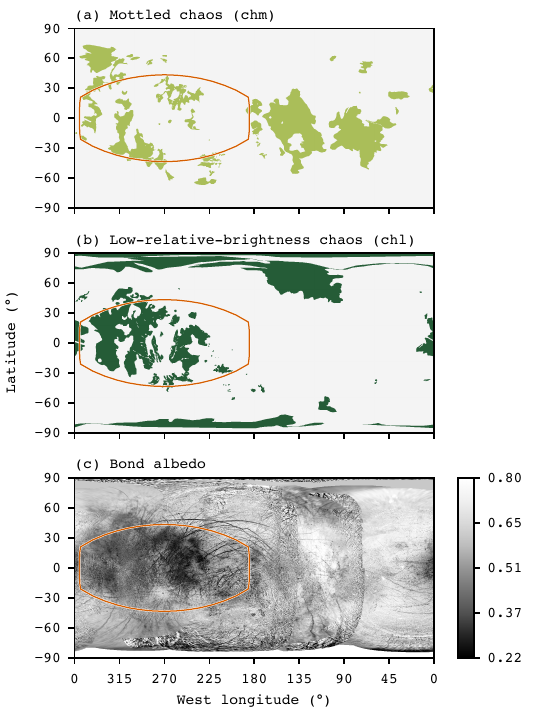}}
\caption{Surface-process maps used in this study. Panels (a) and (b) show the mottled-chaos (\texttt{chm}) and low-relative-brightness chaos (\texttt{chl}) units, respectively, from the global geologic map. Panel (c) shows the Bond-albedo field. The geologic masks identify morphologically defined chaos terrains independently of the JWST spectra, whereas Bond albedo traces continuous variations in surface state. The orange contour encloses $\approx$75\% of the modeled trailing-hemisphere electron flux \citep{yoffe2026geant4}.}
\label{fig:process_maps}
\end{figure}

We use the high-resolution Bond-albedo map of Europa \citep[][Figure~\ref{fig:process_maps}c]{mergny2025bond}. Bond albedo reflects variations in composition, darkening, particle-scale scattering, and regolith structure \citep[e.g.,][]{hapke2012theory}, as well as exogenic alteration. The latter is most evident on the trailing hemisphere, where magnetospheric irradiation is associated with hydrated sulfur-bearing material \citep{carlson2005distribution,hayes2025insights}. This field partly overlaps with \texttt{chl}, whose definition includes low relative brightness but is restricted to mapped chaos morphology. Comparing the two distinguishes variability associated with low-brightness chaos from that linked to broader albedo-related surface-state variations.

\section{Associating spatial--spectral variability to surface processes}
\label{sec:svd_surface_correlations}

\textcolor{black}{The spatial distribution and spectral shape of the dominant modes of variability provide complementary constraints on their relation to the surface environment. We compare the photometry-corrected zeroth mode, $u^{(0)}-P$, and the first spatial mode, $u^{(1)}$, with the geologic and Bond-albedo maps, accounting for their spatial overlap. We also examine whether the principal spectra change in shape across geometry stacks.}

\subsection{Spatial mode associations with mapped surface fields}

\textcolor{black}{For each spectral band and geometry stack, we fit each spatial mode separately to the projected Bond-albedo and chaos maps using linear regressions with geometry-dependent intercepts. The coefficient of determination, $R^2$, measures the fraction of spatial-mode variance explained by each field independently. Because the maps share spatial structure (Figure~\ref{fig:process_maps}), we also calculate partial $R^2$, which measures the fraction of the remaining variance explained by each field after accounting for the others. We estimate uncertainty in the fitted associations and their relative strengths using a paired bootstrap procedure. In each realization, we perturb the spectra within their measurement uncertainties and resample spatial blocks sized to the effective IFU point-spread function (PSF) to account for correlations between neighboring spaxels. Each selected block includes the spatial-mode values and all surface-field values at the same spaxel locations. Comparing the fields within the same realization determines whether differences in fit quality are statistically resolved. Indistinguishable fields are reported jointly; cases without a supported preference remain unresolved. The full procedure is described in Appendix~\ref{app:controlled_surface_correlations}.}

\begin{figure*}[t!]
\centering
\includegraphics[width=\textwidth,keepaspectratio]{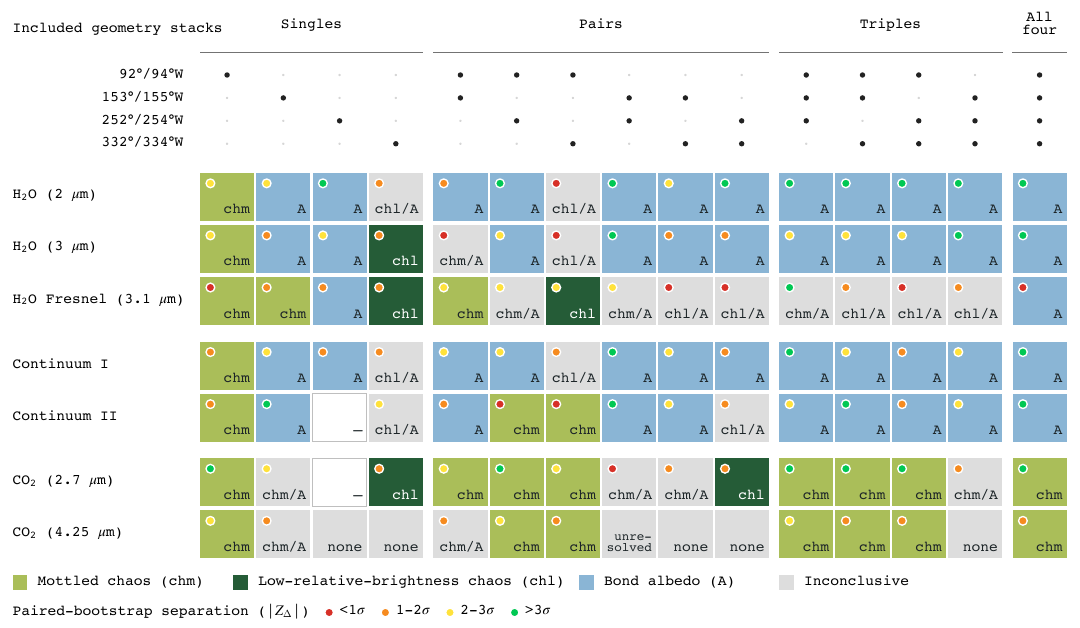}
\caption{\textbf{Surface associations of dominant spectral variability across observing geometries.}
For each of seven spectral bands, cells show the surface-field assignment of the first spatial mode, $u^{(1)}$, obtained from the corresponding geometry stack. Columns represent the four individual observing geometries, six pairs, four triples, and the complete four-geometry stack; black dots above the matrix indicate the geometries included in each decomposition. Cell colors distinguish mottled chaos material (\texttt{chm}), low-relative-brightness chaos material (\texttt{chl}), and Bond albedo ($A$). Gray cells indicate statistically unresolved alternatives or no retained association (\texttt{none}); dashes indicate excluded cases. Multiple-field assignments represent unresolved alternatives. Colored dots within cells indicate the paired-bootstrap separation significance, $|Z_\Delta|$, between competing surface-field assignments.}
\label{fig:surface_association_summary}
\end{figure*}

\textcolor{black}{Across the analyzed spectral bands and geometry stacks, the first spatial mode, $u^{(1)}$, shows the most geographically coherent associations with the mapped surface fields. The photometry-corrected zeroth mode, $u^{(0)}-P$, can also show strong associations, but these vary more among geometry stacks and are more often unresolved between overlapping fields (Appendix~\ref{app:controlled_bootstrap}). This pattern is consistent with the SVD hierarchy: $u^{(0)}-P$ collects residual contributions from multiple surface processes that modulate the amplitude of the shared mean band shape, whereas $u^{(1)}$ isolates the leading spatially coherent departure from that shape. Its more selective associations suggest that spectral form distinguishes the mapped surface environments more consistently than amplitude alone. Figure~\ref{fig:surface_association_summary} summarizes the assignments of $u^{(1)}$ across all seven spectral bands and 15 geometry stacks. The corresponding $R^2$ values, $\Delta R^2$, and paired-bootstrap separation significances are reported in Tables~\ref{tab:controlled_surface_g235h} and~\ref{tab:controlled_surface_g395h}, for G235H/F170LP and G395H/F290LP, respectively.}

\begin{figure*}[t!]
\centering
\includegraphics[width=\textwidth,keepaspectratio]{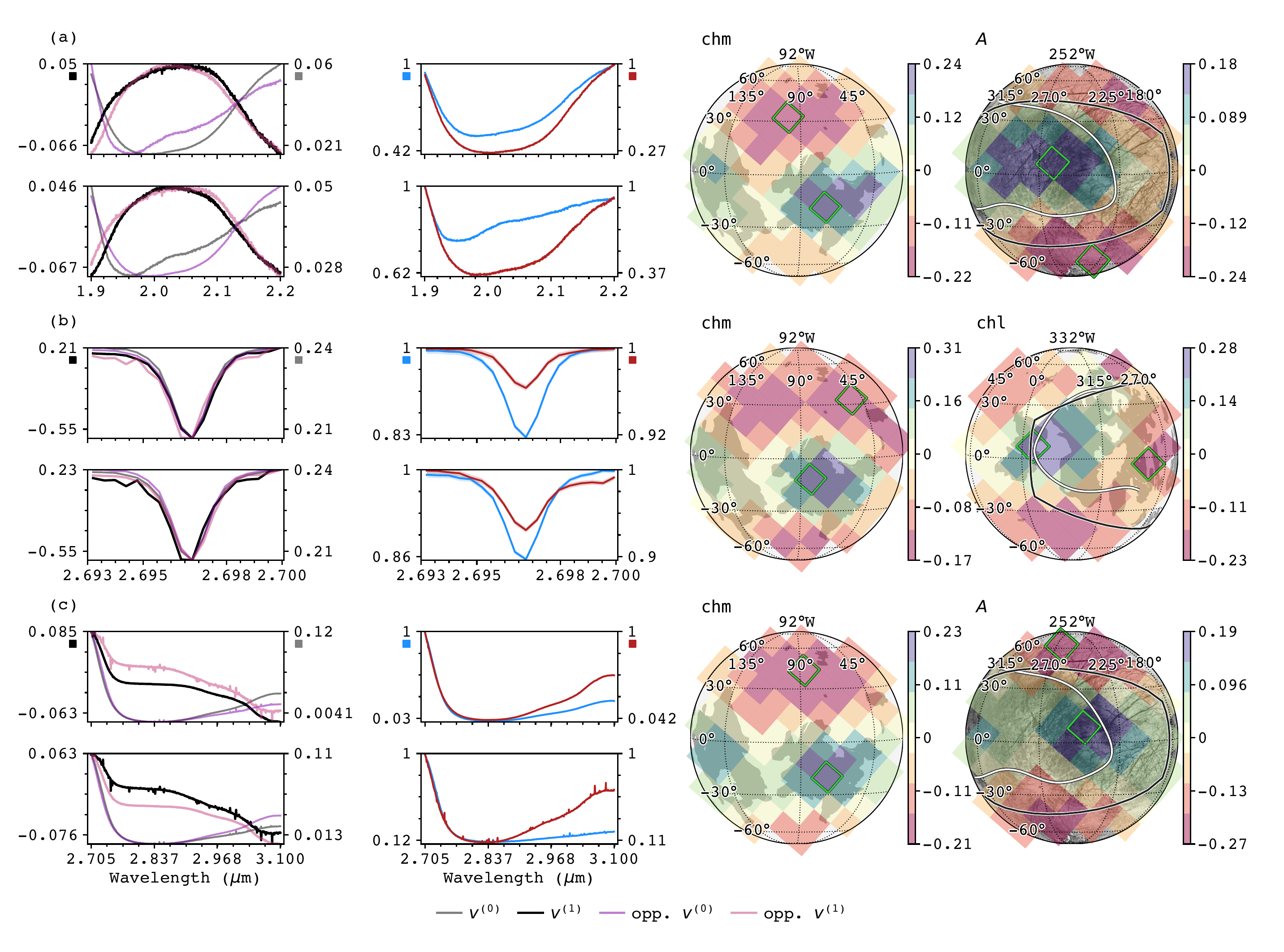}
\caption{\textcolor{black}{Spectral shapes and surface associations for the G235H/F170LP bands: (a) $2~\mu$m H$_2$O, (b) $2.7~\mu$m CO$_2$, and (c) $3~\mu$m H$_2$O. Each row connects the recovered spectral variability (left) to the observed spectral contrast (middle) and its spatial distribution (right). For each band, the upper and lower rows show the geometry stacks with the strongest controlled association with a chaos unit and Bond albedo (or another chaos unit), respectively. Left: principal spectra $v^{(0)}$ and $v^{(1)}$, compared with those selected for the alternative association (``opp.''). Curves are rescaled for presentation; the ordinates indicate their respective extrema, with black and gray squares identifying the corresponding spectra. Middle: spectra sampled at the positive and negative extrema of the first spatial mode, $u^{(1)}$. Blue and red squares identify the spectra corresponding to the left and right ordinates, respectively. Uncertainties are shown but are generally smaller than the plotted line widths. Right: measured spaxel values of $u^{(1)}$ overlaid on the corresponding surface field. Green outlines mark the sampled spaxels; labels give the sub-observer west longitude, and color scales indicate $u^{(1)}$. White and black contours enclose regions with mean Bond albedo below 0.45 and $\approx$75\% of the modeled trailing-hemisphere electron flux, respectively.}}
\label{fig:u1_surface_associations_g235h}
\end{figure*}

\begin{figure*}[t!]
\centering
\includegraphics[width=\textwidth,keepaspectratio]{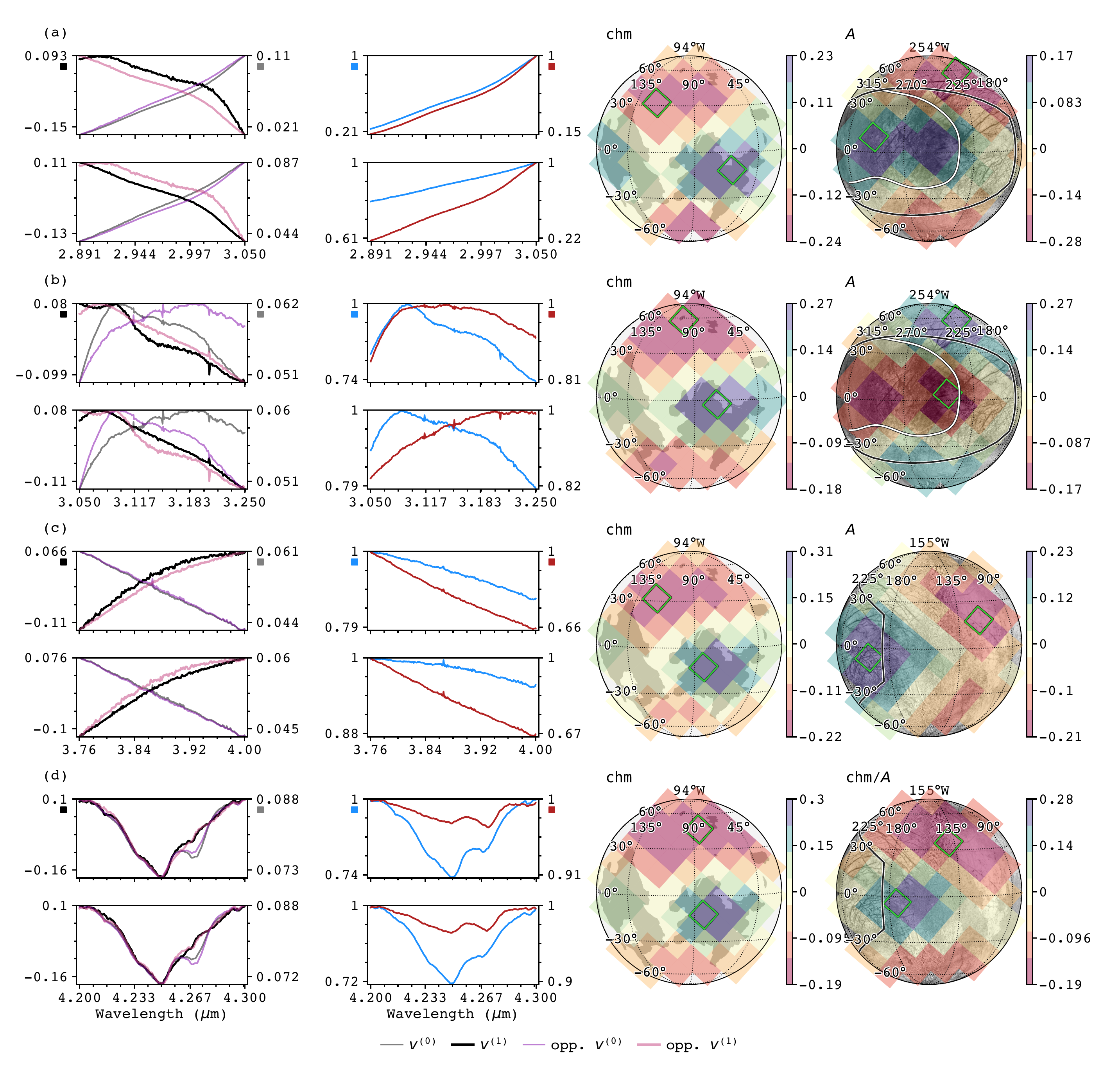}
\caption{Spectral shapes and surface associations of Europa's first spatial mode, $u^{(1)}$, for the G395H/F290LP bands: (a) Continuum~I, (b) the 3.1~$\mu$m H$_2$O Fresnel peak, (c) Continuum~II, and (d) the 4.25~$\mu$m CO$_2$ absorption complex. The layout follows Figure~\ref{fig:u1_surface_associations_g235h}.}
\label{fig:u1_surface_associations_g395h}
\end{figure*}

\textcolor{black}{Across spectral bands and geometry stacks $u^{(1)}$ is most consistently associated with mottled chaos material (\texttt{chm}) in the CO$_2$ bands, whereas its associations in the H$_2$O bands and broadband continua more often favor Bond albedo (Figure~\ref{fig:surface_association_summary}). The preference for mottled chaos is more robust for the 2.7~$\mu$m CO$_2$ band than for the 4.25~$\mu$m band. When the leading hemisphere is viewed directly, the H$_2$O spatial modes also follow mottled chaos, but broader contrasts associated with low-albedo terrain predominate in other views. Spectra sampled at the extrema of $u^{(1)}$ differ in absorption strength and shape, most clearly in the double-lobed 3.1~$\mu$m Fresnel peak, which is enhanced in leading-hemisphere chaos and suppressed over low-albedo trailing terrain (Figure~\ref{fig:u1_surface_associations_g395h}b). CO$_2$ absorption is more localized, with enhancements occupying only parts of the mapped chaos units and extending beyond their boundaries in some regions (Figs.~\ref{fig:u1_surface_associations_g235h}b and~\ref{fig:u1_surface_associations_g395h}d). These comparisons show that the surface associations of the dominant change in spectral shape depend on both the spectral band and the sampled environment.}

\subsection{Surface organization of spectral morphology}

\textcolor{black}{We next test whether the principal spectral shapes vary across geometry stacks. Each stack is decomposed independently, so its first principal spectrum describes departures from a different zeroth principal spectrum. To compare these departures on a common basis, we project the contribution of the zeroth principal spectrum from the joint four-geometry decomposition, $v_\star^{(0)}$, out of each stack. Decomposing the residual matrices yields the leading residual spectra, $v_{\perp,i}^{(0)}$, and their spatial modes, $u_{\perp,i}^{(0)}$. These provide common-reference counterparts to the original first principal spectra and spatial modes.}

\textcolor{black}{We compare the mean-centered, unit-normalized residual spectra using a distance independent of their arbitrary SVD signs, grouping spectra with similar shapes. A paired bootstrap propagates measurement uncertainties through the analysis, recomputing the common reference in each realization; stacks sharing an observation use the same perturbation of that observation. The clustering procedure and tests of a common spectral shape are described in Appendix~\ref{app:morphologies}.}

\begin{figure*}[t!]
\centering
\includegraphics[width=\textwidth,keepaspectratio]{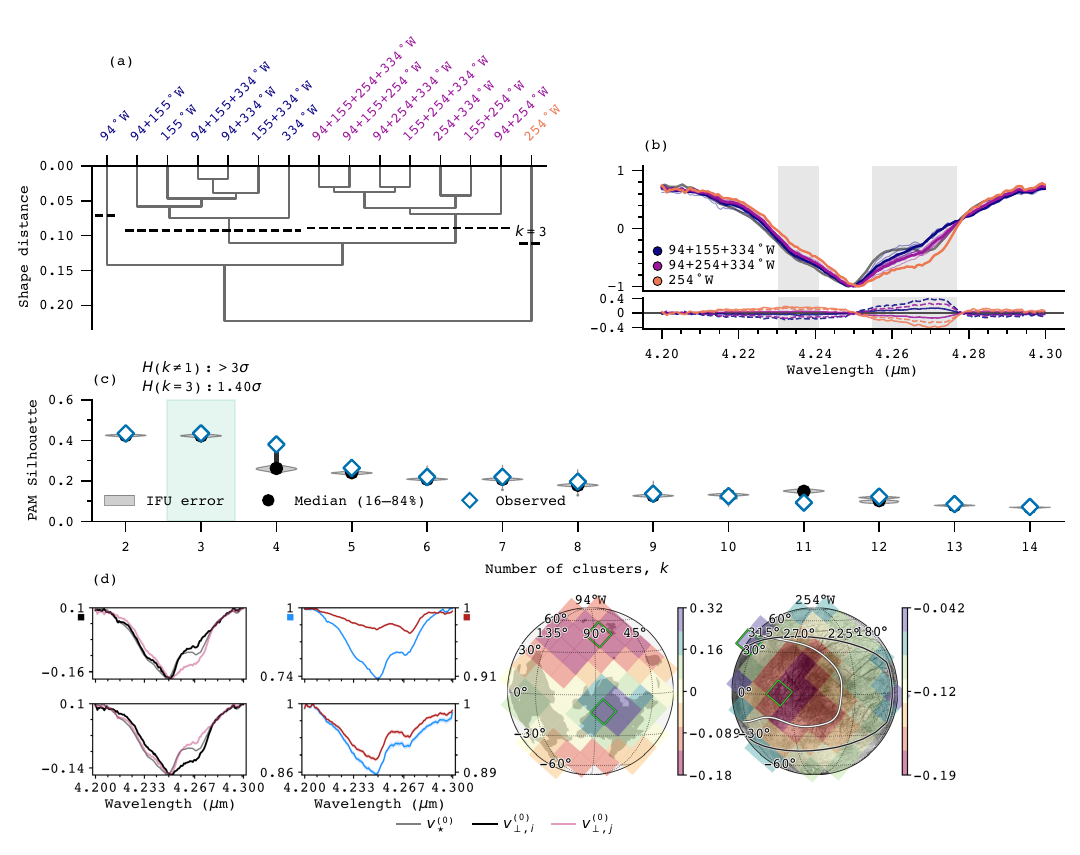}
\caption{\textcolor{black}{Residual spectral shapes of the $4.25~\mu$m CO$_2$ absorption complex across geometry stacks. A common reference spectrum, $v_{\star}^{(0)}$, derived from the joint four-geometry decomposition, is projected out of each stack and recomputed in each bootstrap realization.
(a) Average-linkage hierarchy of the mean-centered, unit-normalized residual spectra, using the spectral-shape distance. Colored labels identify the silhouette-optimal $k=3$ PAM partition; dashed lines mark its division in the hierarchy.
(b) Leading residual spectra, $v_{\perp,i}^{(0)}$, recovered after removal of the common reference and colored by cluster, with medoids identified in the legend and departures from each medoid shown below. Shaded regions contain 80\% of the morphological variance; the common reference, $v_{\star}^{(0)}$, is shown in gray. Spectra are normalized and sign-aligned for comparison.
(c) Mean silhouette width for each number of clusters, $k$. Diamonds mark observed values. Gray violins show paired IFU-error bootstrap distributions, with black circles marking their medians and bars spanning the 16th--84th percentiles. Annotations give the significance of rejecting a common shape, $H(k\neq1)$, and the preference for the selected number of clusters over the next-best alternative.
(d) The two individual geometries with the greatest residual-shape separation. Left: the leading residual spectrum of geometry $i$, $v_{\perp,i}^{(0)}$ (black), the common reference, $v_\star^{(0)}$ (gray), and the residual spectrum of the other geometry, $v_{\perp,j}^{(0)}$ (pink). Middle: spectra sampled at the extrema of the spatial mode, $u_{\perp,i}^{(0)}$. Right: maps of $u_{\perp,i}^{(0)}$, with sampled spaxels outlined in green. Surface fields provide spatial context. White and black contours enclose regions with mean Bond albedo below 0.45 and $\approx$75\% of the modeled trailing-hemisphere electron flux, respectively.}}
\label{fig:CO2_morphology_analysis}
\end{figure*}

\begin{figure*}[t!]
\centering
\includegraphics[width=\textwidth,keepaspectratio]{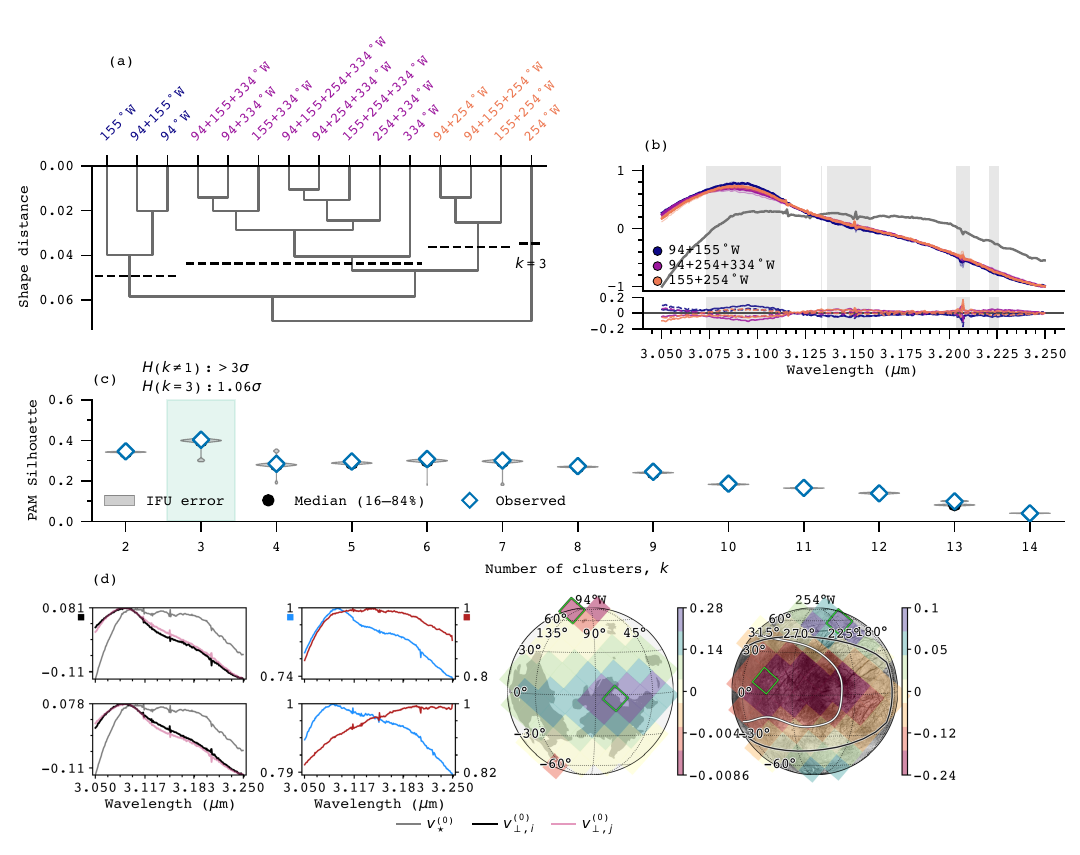}
\caption{Dominant residual spectral morphology of the $3.1~\mu$m H$_2$O Fresnel peak across the 15 geometry stacks, presented as in Figure~\ref{fig:CO2_morphology_analysis}. Panels (a)--(c) compare the
leading residual spectra after removal of the common four-geometry
spectrum, $v_{\star}^{(0)}$, and show the silhouette-optimal $k=3$
partition. Panel (d) compares the spectral and spatial modes of the two
individual geometries with the largest residual-shape separation.}
\label{fig:Fresnel_morphology_analysis}
\end{figure*}

\textcolor{black}{We illustrate the spectral-shape analysis with the 4.25~$\mu$m CO$_2$ complex (Figure~\ref{fig:CO2_morphology_analysis}) and the 3.1~$\mu$m H$_2$O Fresnel peak (Figure~\ref{fig:Fresnel_morphology_analysis}), which exhibit distinct spectral responses across Europa's surface environments. For both bands, the single-shape hypothesis is rejected at $>3\sigma$, establishing that the dominant spectral form changes across geometry stacks. Among partitions into $k=2,\ldots,14$ clusters, $k=3$ receives the highest ranking in both bands, although its preference over $k=2$ is modest. For CO$_2$, the three clusters separate stacks excluding the $254^\circ$W view, mixed stacks containing it, and that view alone. Stacks excluding this view retain a stronger short-wavelength shoulder near 4.23~$\mu$m, whereas those containing it have broader residual profiles on the long-wavelength side near 4.27~$\mu$m. For the Fresnel peak, the three clusters separate leading-only stacks, stacks containing the low-albedo $334^\circ$W view, and stacks containing $254^\circ$W but excluding $334^\circ$W. The leading-only stacks exhibit a more pronounced double-lobed peak spatially associated with Tara and Powys Regiones (Figure~\ref{fig:u1_surface_associations_g395h}b).}

\subsection{Regional associations of CO$_2$ absorption depth with thermal inertia}

\textcolor{black}{To assess whether regional CO$_2$ signatures are associated with thermophysical properties of the regolith that need not follow mapped geologic boundaries, we use thermal inertia as an independent constraint. We adopt a recently published thermal-inertia map of Europa \citep{howes2026thermal}, derived by fitting a thermophysical model to diurnal brightness temperatures measured by Galileo's Photopolarimeter-Radiometer (PPR). Inferring thermal inertia requires jointly fitting Bond albedo to daytime and nighttime measurements, a constraint that limits the map's spatial coverage. We focus on the $155^\circ$W view, where the available map overlaps Powys Regio and surrounding terrain, and the corresponding $153^\circ$W view for the 2.7~$\mu$m band. Our regional analysis uses the best-fit map; its bootstrap uncertainties quantify spectral measurement and spatial sampling uncertainties, conditional on the adopted thermal-inertia values.}

\textcolor{black}{We use CO$_2$ absorption depth as a directly interpretable spectral quantity, comparing depths measured from the rectified data cube with the thermal-inertia map over their common spatial coverage (Figure~\ref{fig:CO2_absorption}). Applying a conditional-association analysis analogous to that used for the spatial modes, we find that stronger absorption in the 4.25~$\mu$m complex remains associated with lower thermal inertia in the $155^\circ$W view after accounting for both chaos fields and Bond albedo (partial $R^2=0.85$). Greater \texttt{chm} coverage retains a positive association after accounting for thermal inertia and the other mapped fields (partial $R^2=0.70$). The paired bootstrap procedure indicates a modest preference for the thermal-inertia association, with the two partial $R^2$ values separated by $1.57\sigma$ (Appendix~\ref{app:co2_thermal_associations}). For the 2.7~$\mu$m band ($153^\circ$W), stronger absorption likewise accompanies lower thermal inertia and greater mottled-chaos coverage, but whether either association prevails remains statistically unresolved.}

\section{Discussion}
\label{sec:discussion}

Across spectral bands and geometry stacks, CO$_2$ variability is most consistently associated with mottled chaos material (\texttt{chm}), whereas water-ice and broadband continuum variability more often follow Bond albedo (Figure~\ref{fig:surface_association_summary}). Water-ice variability also distinguishes mottled chaos in the leading-hemisphere view, but this association is no longer retained when additional views containing extensive low-albedo terrain enter the joint decomposition. These contrasts show that the surface associations of spectral variability depend on both the band and the observed environment.

The first spatial mode, $u^{(1)}$, generally shows stronger and more stable associations with the mapped surface fields than the photometry-corrected zeroth mode, $u^{(0)}-P$ (Appendix~\ref{app:controlled_bootstrap}). These associations indicate that the surface environments are more consistently distinguished by changes in spectral shape than by changes in the overall strength of a shared profile. The residual spectra provide a complementary constraint: after removal of a common reference component, \textcolor{black}{a single shared spectral shape is rejected for every band (Table~\ref{tab:v1_morphology_pam_summary}). The form of the recovered variability itself changes with the sampled environment. Independent thermophysical analyses likewise find little systematic correspondence between thermal inertia and mapped geologic boundaries \citep{thelen2024subsurface,howes2026thermal,lange2026thermophysical}, indicating that geologic morphology does not uniquely determine surface state.}

\subsection{Variability in water-ice bands}
\label{sec:discussion_water_ice}

Water-ice bands differ in their associations with the mapped surface fields. Variability in the broad H$_2$O absorption depths and continuum reflectance is most consistently associated with Bond albedo, while the 3.1~$\mu$m Fresnel peak retains stronger associations with chaos material in some geometries. These differences indicate that the analyzed bands respond to distinct combinations of surface properties, as discussed below for each band.

\begin{figure}[t]
\centering
\includegraphics[width=\textwidth,height=0.70\textheight,keepaspectratio]{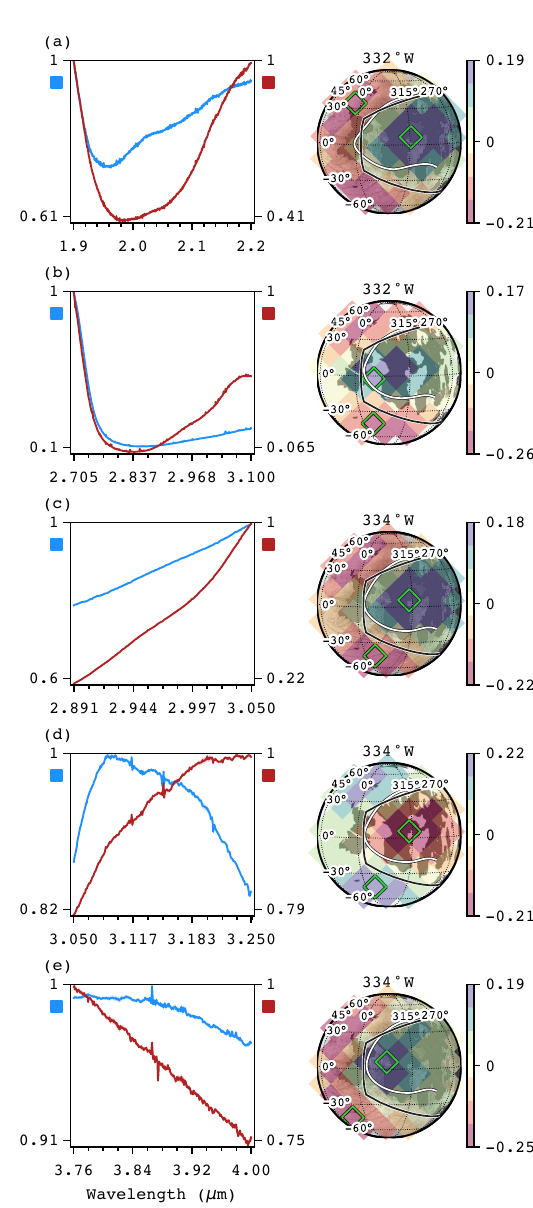}
\caption{Spectral and spatial expression of the first spatial mode,
$u^{(1)}$, in the $\sim$334$^\circ$W sub-Jovian view, illustrating the spatial expression of the water-ice and continuum bands. Panels show (a) the 2~$\mu$m H$_2$O band, (b) the
3~$\mu$m H$_2$O band, (c) Continuum~I, (d) the 3.1 $\mu$m Fresnel peak, and
(e) Continuum~II. The left panels show endmember spectra sampled at the
positive and negative extrema of $u^{(1)}$; the right panels show the
corresponding projected spaxel values of
$u^{(1)}$, overlaid on the corresponding chaos or Bond-albedo field. The white and black contours enclose regions with a mean Bond albedo below 0.45 and $\approx$75\% of the modeled trailing-hemisphere electron flux, respectively.}
     \label{fig:chl_water}
\end{figure}

\subsubsection{2 micron absorption band}

\textcolor{black}{Variability in the depth of the $2~\mu$m H$_2$O absorption band is most consistently associated with Bond albedo across geometry stacks, but with mottled chaos in the leading-hemisphere view (Figure~\ref{fig:surface_association_summary}).} The band is broad and unsaturated, making its depth sensitive to the effective optical path length through the ice. Its first principal spectrum, $v^{(1)}$, captures variability primarily in absorption depth. The albedo association is strongest in the lowest-albedo trailing-hemisphere view, where spectra sampled at the positive and negative extrema of $u^{(1)}$ have relative absorption strengths of approximately 0.38 and 0.63, respectively (Figure~\ref{fig:u1_surface_associations_g235h}a). A separate difference in the band profile appears in the trailing-hemisphere zeroth principal spectrum, $v^{(0)}$, which contains a broad 2.05~$\mu$m shoulder consistent with irradiation-associated distortion \citep{hayes2025insights}.

The shallow absorption and broad shoulder may reflect the combined effects of ice texture and non-ice constituents. On the trailing hemisphere, the intense flux of lower-energy electrons deposits much of its energy within the shallow surface, where irradiation can modify both ice structure and composition \citep[e.g.,][]{cooper2001energetic}. Comparable distortion and broadening have been reproduced using hydrated sulfuric acid and hydrated salts \citep{carlson2005distribution,dalton2007linear,hayes2025insights}. Galileo/NIMS analyses also inferred coarser water-ice grains in trailing-hemisphere terrain and attributed their distribution to magnetospheric sputtering \citep{cassidy2013magnetospheric}. Coarser grains alone, however, would strengthen the absorption in pure ice \citep{clark1981water} and cannot explain its observed weakening relative to the leading hemisphere. Their spectral effect depends on the surrounding material: laboratory mixtures yield comparable band strengths for different combinations of particle size, darkening agent, and abundance \citep{hayes2026experimental}, while Bayesian radiative-transfer analyses likewise infer coarse ice within multicomponent regoliths \citep{mermy2025microphysics}. This evidence implies that the measured band depth alone cannot distinguish grain-size effects from compositional changes.

On the leading hemisphere, the spectra sampled at the positive and negative extrema of the first spatial mode, $u^{(1)}$, have relative absorption strengths of approximately 0.58 and 0.73, respectively (Figure~\ref{fig:u1_surface_associations_g235h}a). The chaos-associated spectra differ in albedo by only several percent and show variability in absorption depth while retaining smooth profiles without the 2.05~$\mu$m shoulder. The smoother profiles provide less direct evidence for irradiation-associated distortion, consistent with the deeper penetration and lower near-surface energy deposition of the leading-hemisphere electron population \citep{paranicas2009europa, nordheim2018preservation}. Instead, local differences in ice texture and composition may contribute to the depth contrast. The anomalous ice texture inferred across Tara and Powys Regiones \citep{ligier2016vlt, cartwright2025jwst} and the reduced thermal inertia at Tara Regio and the anti-Jovian lobe of Powys Regio \citep{thelen2024subsurface,howes2026thermal} are consistent with elevated porosity, which may modify the absorption through changes in photon transport and multiple scattering \citep{hapke2008bidirectional}. Signatures of irradiated NaCl in Tara Regio and eastern Powys Regio independently indicate compositional heterogeneity within leading-hemisphere chaos \citep{trumbo2019sodium}, although their contribution to the $2~\mu$m contrast remains uncertain.

The $2~\mu$m band thus separates a strong trailing-hemisphere contrast consistent with irradiation-altered mixtures from a subtler leading-hemisphere contrast associated with chaos, which is no longer recovered when low-albedo terrain dominates the variability.

\subsubsection{3 micron fundamental absorption minimum}

The 3~$\mu$m H$_2$O band is found to be associated primarily with Bond albedo (Figure~\ref{fig:surface_association_summary}), but this association becomes pronounced only in geometry stacks dominated by the
lowest-albedo terrain. Unlike the 2~$\mu$m band, the fundamental
absorption is nearly saturated and preferentially samples the uppermost optical
layer. Its first principal spectrum modifies mainly the redward lobe, while the
band core remains nearly unchanged. In the leading-hemisphere view, spectra at
both extrema of $u^{(1)}$ approach zero reflectance. In the trailing-hemisphere view, where Bond albedo is uniquely preferred, the corresponding absorption
strengths decrease by about 10\% and 6\%,
respectively (Figure~\ref{fig:u1_surface_associations_g235h}c). The spectrum
most strongly associated with low albedo has the shallowest absorption and an
almost flat redward lobe between approximately 2.85 and 3.10~$\mu$m, whereas
the higher-albedo spectrum recovers more strongly toward 3.1~$\mu$m. 

This band exhibits the most spatially and morphologically consistent
temperature-related response among the water-ice bands. Across geometry
stacks, its spatial modes remain elongated about the equator, while the
corresponding principal spectra retain the same general form
(Figs.~\ref{fig:u1_surface_associations_g235h}c and
\ref{fig:chl_water}b). This coherence is consistent with diurnal solar forcing as an important large-scale control. Laboratory measurements show that the broad 3~$\mu$m fundamental varies with temperature and ice phase and are consistent with this interpretation, but do not disambiguate between the two \citep{mastrapa2009optical}. The flatter and shallower minimum over the low-albedo trailing hemisphere indicates additional modification of the uppermost ice, consistent with the 3.1~$\mu$m Fresnel-peak variability discussed below.

\subsubsection{Broadband continuum features}

The two broadband continuum bands show similar but not identical dependencies on the surface environment. In both, the only significant association with \texttt{chm} occurs in the leading-hemisphere view, where their spatial modes are centered on Tara and Powys Regiones. Continuum~I also exhibits a structured spectral shoulder, whereas Continuum~II retains weaker tendencies toward \texttt{chm} in several additional geometry stacks, suggesting a chaos-sensitive component that is weaker in Continuum~I. Their spatial expressions diverge most clearly in the $334^\circ$~W view. Continuum~I is broadly distributed and more closely follows the \texttt{chl} and Bond-albedo fields, whereas Continuum~II is more strongly localized in the western region toward sub-Jovian longitudes (Figure~\ref{fig:chl_water}c,e). While neither association is statistically resolved, the offset indicates that the two bands respond differently to the superposed albedo and low-brightness chaos structures.

The spectral contrast is greater in the lower example shown for each band: the separation between the peak-normalized spectra near the short-wavelength edge of Continuum~I increases from approximately 0.06 to 0.39, while that near the long-wavelength edge of Continuum~II increases from approximately 0.13 to 0.21 (Figure~\ref{fig:u1_surface_associations_g395h}a,c). Previous work has used the wavelength of the 3.6~$\mu$m reflectance maximum as a temperature proxy and combined the 3.63-to-2.27~$\mu$m reflectance ratio with the 2~$\mu$m band depth to estimate grain size \citep{filacchione2019serendipitous}. These bands illustrate the sensitivity of the broader spectrum to temperature and ice texture, but do not uniquely identify the properties responsible for the different spatial patterns recovered here.

\subsubsection{3.1 micron Fresnel peak}


The 3.1~$\mu$m H$_2$O Fresnel peak exhibits the most distinct behavior among the water-ice bands, tracing crystallinity in the uppermost optical layer \citep{hansen2004amorphous}. Previous observations with the Jovian Infrared Auroral Mapper (JIRAM) aboard Juno and with JWST have shown that its expression varies substantially across Europa \citep{filacchione2019serendipitous,cartwright2025jwst}. \textcolor{black}{This variability is expected to reflect the competition between thermal recrystallization, which promotes the ordered arrangement of water molecules in a crystal lattice, and radiation-induced amorphization, which disrupts the lattice. The relative rates of these processes depend on temperature and the local radiation environment \citep{mergny2025blinking,moingeon2026reappraisal}. Whereas the other H$_2$O bands strengthen or weaken similarly over low-latitude leading-hemisphere chaos and low-albedo trailing terrain, the double-lobed structure of the Fresnel peak is enhanced over the former and suppressed over the latter (Figure~\ref{fig:u1_surface_associations_g395h}b; Figures~\ref{fig:Fresnel_morphology_analysis} and~\ref{fig:chl_water}d).}

Because recrystallization depends strongly on temperature, the shape of the Fresnel peak is expected to vary with latitude through diurnal thermal forcing and locally with albedo and porosity \citep{mergny2025blinking}. In geometry stacks that predominantly cover the leading hemisphere, its variability follows \texttt{chm}, but with modest association (Figure~\ref{fig:surface_association_summary}). This may reflect enhanced crystallinity at warmer, lower latitudes, where recrystallization can outpace radiation-induced amorphization, with local modulation by the albedo and ice texture of low-latitude chaos \citep{mergny2025blinking,cartwright2025jwst,yoffe2026spectral}.

Mixed and trailing-side geometry stacks more often favor other fields or unresolved combinations. On the trailing hemisphere, both the low albedo and the approximately equatorial location of this terrain should raise the diurnal peak temperature and promote recrystallization against radiation-induced amorphization \citep{mergny2025blinking,yoffe2026spectral, lange2026thermophysical}, strengthening the double-lobed structure. The observed suppression opposes the enhancement expected from thermal recrystallization alone, suggesting a compositional influence consistent with radiolytic products concentrated in the equatorial low-albedo terrain \citep{carlson2005distribution,hayes2025insights}.

\subsection{Variability in carbon dioxide absorption}

\begin{figure*}[t!]
\centering
\includegraphics[width=\textwidth,keepaspectratio]{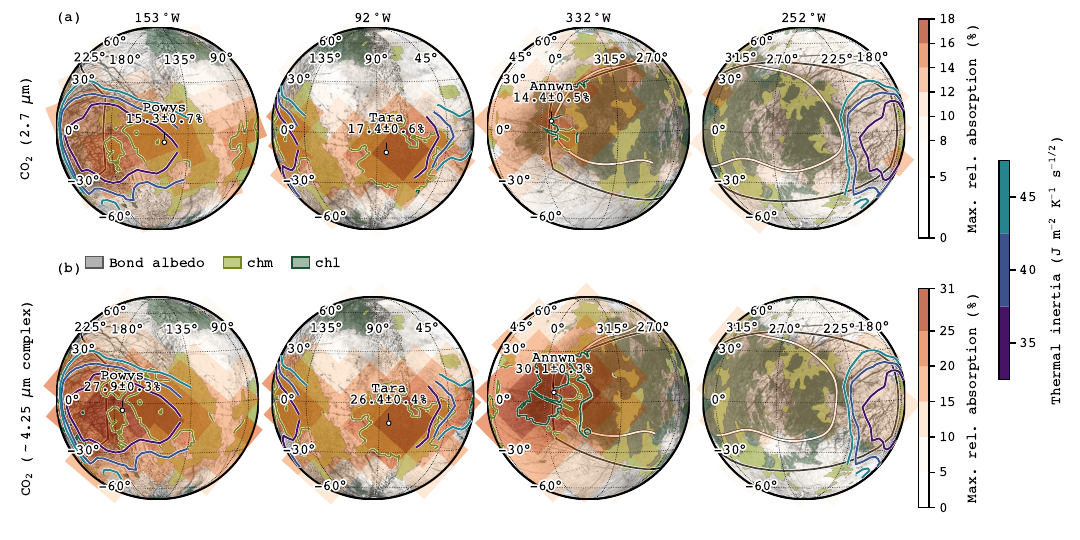}
\caption{Relative CO$_2$ absorption at (a) 2.7 and (b) 4.25~$\mu$m. Orange shading gives the maximum measured absorption in individual spaxels, projected onto Europa and overlaid on Bond albedo (gray) and the \texttt{chm} and \texttt{chl} chaos units (light and dark green, respectively). Labels give the maximum measured absorption within each localized region and its propagated uncertainty. The white and black contours enclose regions with a mean Bond albedo below 0.45 and $\approx$75\% of the modeled trailing-hemisphere electron flux, respectively. Colored contours mark smoothed best-fit thermal-inertia levels for Galileo/Photopolarimeter-Radiometer (PPR) measurements \citep{howes2026thermal}.}
\label{fig:CO2_absorption}
\end{figure*}

Previous observations localized the strongest 4.25~$\mu$m CO$_2$ absorption to Tara and Powys Regiones, linking the enrichment to chaos terrain, commonly interpreted as relatively recent resurfacing
\citep{trumbo2023distribution,villanueva2023endogenous}. Subsequent JWST analyses identified three localized CO$_2$ maxima, all
confined to the leading-hemisphere portions of distinct chaos regions---Tara, Powys, and Annwn Regiones---with anomalous H$_2$O-ice spectral behavior in some of the same areas \citep{goldberg2025investigating,cartwright2025jwst,yoffe2026spectral}. These observations establish a recurring spatial association, but do not distinguish recent CO$_2$ supply from local controls on its retention and spectral expression. Here, we place these detections in a common geologic context. Both CO$_2$ bands are most strongly associated with mottled chaos, particularly in stacks containing the leading hemisphere. The 2.7~$\mu$m band largely preserves this pattern, shifting toward low-brightness chaos or becoming unresolved with Bond albedo in trailing-side views (Figure~\ref{fig:u1_surface_associations_g235h}b). The 4.25~$\mu$m complex likewise resolves uniquely to mottled chaos wherever a single association is identified, with the association weakening or becoming unresolved toward trailing-side views (Figure~\ref{fig:u1_surface_associations_g395h}d). After removal of the common reference spectrum, the residual spectra reject a single CO$_2$ shape, showing that the differential profile changes with the sampled surface environment (Figure~\ref{fig:CO2_morphology_analysis}).

\subsubsection{2.7 micron absorption band}

The narrow feature near 2.7~$\mu$m is the $\nu_1+\nu_3$ combination mode of solid CO$_2$, arising from simultaneous excitation of its symmetric and asymmetric stretching vibrations \citep{he201812co2}. Its narrow, matrix-sensitive profile provides a complementary diagnostic to
the stronger $\nu_3$ fundamental near 4.25~$\mu$m and is also sensitive to the physical state of the CO$_2$ ice
\citep{white2012laboratory,he201812co2}. On the leading hemisphere, $u^{(1)}$ delineates enhanced absorption over Tara Regio and western Powys Regio. Both coincide with terrain classified as \texttt{chm}, consistent with previous detections \citep{trumbo2023distribution,villanueva2023endogenous}. The absorption reaches approximately 17\% and 15\%, respectively, with the western Powys Regio maximum exhibiting a more diffuse spatial distribution (Figure~\ref{fig:CO2_absorption}a).

Across the trailing hemisphere, no coherent enhancement is evident. A localized relative-absorption maximum of approximately 14\% nevertheless occurs
at the sub-Jovian margin of the leading hemisphere, within Annwn Regio. This enhancement is confined to part of Annwn and does not extend across the broader
\texttt{chl} terrain (Figure~\ref{fig:u1_surface_associations_g235h}b), much of which overlaps the lens-shaped locus of low-energy electron irradiation \citep{paranicas2009europa}. Because these electrons deposit their energy predominantly within the shallow surface \citep{yoffe2026geant4}, the resulting
processing could modify CO$_2$ retention, its local host environment, or the regolith microphysics, potentially weakening the 2.7~$\mu$m absorption outside
the Annwn Regio maximum.

\subsubsection{4.25 micron asymmetric-stretch complex}

The CO$_2$ $\nu_3$ complex comprises a broad absorption near 4.25~$\mu$m and a narrower minimum near 4.27~$\mu$m. Their physical origins remain uncertain, and laboratory spectra allow several host environments and formation pathways. CO$_2$--H$_2$O mixtures associate the 4.25~$\mu$m absorption with CO$_2$ molecules at pore or crack surfaces, an intermediate component near 4.26~$\mu$m with segregated CO$_2$, and the 4.27~$\mu$m absorption with CO$_2$ embedded in H$_2$O-ice \citep{schiltz2024characterization}. Electron irradiation of CaCO$_3$ also produces and retains a similar 4.25--4.27~$\mu$m doublet under Europa-like conditions \citep{pandya2026formation}.

When the spatial-mode analysis resolves a single mapped field, the first spatial mode, $u^{(1)}$, is associated with mottled chaos material (\texttt{chm}; Figure~\ref{fig:surface_association_summary}). In geometry stacks containing the leading hemisphere, this mode delineates enhanced absorption over Tara Regio, western Powys Regio, and western Annwn Regio, reproducing the
previously identified CO$_2$ lenses \citep[Figs.~\ref{fig:u1_surface_associations_g395h}d and
\ref{fig:CO2_absorption};][]{yoffe2026spectral}. Direct band-depth
measurements identify localized maxima in all three regions, with comparable
absorption depths ranging from approximately 26\% to 30\% (Figure~\ref{fig:CO2_absorption}b). The absorption maximum in western Powys Regio is more localized and pronounced in the 4.25~$\mu$m absorption complex than in the 2.7~$\mu$m band, although both are centered on the same area. \textcolor{black}{In the $254^\circ$W trailing-hemisphere view, none of the mapped surface fields shows a statistically supported association with $u^{(1)}$. The corresponding residual spatial mode shows only weak enhancements toward the sub- and anti-Jovian lobes of the observed hemisphere (Figure~\ref{fig:CO2_morphology_analysis}d).}

After removal of the common reference spectrum, $v_{\star}^{(0)}$, the leading residual spectra retain a broad, approximately triangular form centered near 4.25~$\mu$m, with most of their variation concentrated near 4.23 and 4.27~$\mu$m (Figure~\ref{fig:CO2_morphology_analysis}b). \textcolor{black}{Stacks containing the $254^\circ$W view are broader toward 4.27~$\mu$m, whereas those excluding it retain a stronger short-wavelength shoulder near 4.23~$\mu$m (Figure~\ref{fig:CO2_morphology_analysis}b).} The amplitude of this variability is substantially weaker in the $254^\circ$W trailing-hemisphere view (Figure~\ref{fig:CO2_morphology_analysis}d). The broad 4.25~$\mu$m component is compatible with CO$_2$ at pore or crack surfaces, whereas the redward variation across 4.26--4.27~$\mu$m may reflect segregated or H$_2$O-embedded CO$_2$ \citep{schiltz2024characterization}. \textcolor{black}{Quantum-chemical calculations further show that CO$_2$ molecules at different adsorption sites on amorphous water ice have different $\nu_3$ frequencies, providing a molecular basis for broadening of the absorption profile \citep{bulik2026fizzy}.} The 4.23~$\mu$m shoulder lies blueward of these laboratory components and remains spectrally unresolved. It is strongest in the same geometry stacks for which $u^{(1)}$ is associated with mottled chaos, although this correspondence does not identify its carrier. Irradiated carbonates provide an alternative spectral analog, but the temperature-dependent evolution of their broader 4.27~$\mu$m component does not reproduce the shape recovered here \citep{pandya2026formation}.

\subsection{Joint constraints from the two CO$_2$ bands}

\textcolor{black}{A parsimonious interpretation of the two CO$_2$ bands is that absorption is enhanced in chaos terrain and attenuated where it overlaps the trailing-hemisphere lens of low-energy electron bombardment. The spatial-mode preference for mottled chaos over the other mapped surface fields is more robust for the 2.7~$\mu$m band than for the 4.25~$\mu$m absorption complex (Figure~\ref{fig:surface_association_summary}). However, enhanced absorption extends broadly across Tara Regio, while comparably strong absorption at Powys Regio is concentrated toward its anti-Jovian lobe and potentially extends beyond the mapped chaos boundaries (Figure~\ref{fig:CO2_absorption}b), suggesting additional local controls on CO$_2$ retention and spectral expression. Independent thermophysical constraints indicate low thermal inertia across Tara and western Powys Regiones, consistent with comparatively porous regolith in regions of enhanced CO$_2$ absorption \citep{thelen2024subsurface,howes2026thermal}.}

\textcolor{black}{The regional association of enhanced absorption in the 4.25~$\mu$m complex with low thermal inertia further supports a role for regolith structure in CO$_2$ retention and spectral expression. Laboratory experiments show that porous water ice can retain CO$_2$ through adsorption on internal surfaces and trapping within pores \citep{galvez2008trapping,schiltz2024characterization}, while CO$_2$ can also diffuse and cluster on ice surfaces \citep{he2017diffusion}. A greater accessible internal surface area may accommodate more adsorbed CO$_2$ within the optical path, while diverse adsorption environments can broaden its absorption profile \citep{galvez2008trapping,bulik2026fizzy}. Comparable maximum depths of each CO$_2$ band across morphologically distinct chaos terrains may reflect similar limits on CO$_2$ retention or absorption strength. In this scenario, band depths and shapes reflect both CO$_2$ abundance and regolith microphysics in the optically active layer---the surface layer sampled by reflected light---without uniquely constraining the deeper inventory or replenishment mechanism.}

\textcolor{black}{A porous surface state could also amplify the NaCl signature observed in leading-hemisphere chaos \citep{trumbo2019sodium}, as reduced thermal inertia can raise daytime peak temperatures and promote preferential H$_2$O loss. Sublimation and sputtering can concentrate residual salts, while sublimation of NaCl-bearing ice may produce an optically dominant, porous salt crust \citep{zolotov2001composition,ottersberg2025evolution}. Thermal segregation can likewise increase the local non-ice fraction through preferential sublimation, leaving dark residues \citep{sorli2026thermal}.}

\textcolor{black}{On the trailing hemisphere, chaos terrain overlaps the low-albedo terrain and electron-irradiation lens, showing the weakest CO$_2$ absorption among chaos-associated regions. Much of the electron energy is deposited at depths comparable to those sampled at these wavelengths \citep{yoffe2026geant4}, making irradiation a possible contributor to the weak absorption. This correspondence is consistent with CO$_2$ depletion within the optical layer, but does not uniquely constrain the inventory at greater depth. The weaker trailing-hemisphere contrast and its relatively broader redward shape further indicate that the CO$_2$ environments governing the spectral variability differ from those expressed over leading-hemisphere chaos. Sulfur implantation and the resulting radiolytic chemistry provide an additional means of modifying these environments \citep[e.g.,][]{carlson2005distribution,hayes2025insights}.}

\section{Conclusion}
\label{sec:conclusion}

\textcolor{black}{We analyzed seven spectral bands in JWST/NIRSpec--IFU observations obtained in four viewing geometries to relate Europa's dominant near-infrared spectral variability to independently mapped geology and Bond albedo. The decomposition identifies variability in spectral strength and shape and maps their spatial distributions without prescribing a spectral profile. CO$_2$ variability is most consistently associated with mottled chaos on the leading hemisphere, although enhanced absorption occupies only parts of the mapped units and extends beyond their boundaries (Figure~\ref{fig:CO2_absorption}). Water-ice bands and broadband continua more readily distinguish mottled chaos when low-albedo trailing terrain is out of view. When this terrain contributes to the observations, broader albedo-associated variability can obscure local ice-texture signatures potentially relevant to CO$_2$ retention in western Powys and Annwn Regiones. Comparing these environments shows that the associations recovered over leading-hemisphere chaos do not extend uniformly across Europa, and that the dominant spectral variability pattern depends on both the band and the surface regions sampled.}

\textcolor{black}{The spatial-mode associations favor mottled chaos in both CO$_2$ bands, but this preference is more robust for the 2.7~$\mu$m band than for the 4.25~$\mu$m absorption complex (Figure~\ref{fig:surface_association_summary}; Tables~\ref{tab:controlled_surface_g235h} and~\ref{tab:controlled_surface_g395h}). In Powys Regio and surrounding terrain, enhanced absorption in the 4.25~$\mu$m complex appears more strongly associated with regions of low thermal inertia than with mottled-chaos coverage (Table~\ref{tab:co2_thermal_chm_associations_155w}). For the 2.7~$\mu$m band, neither thermal inertia nor mottled chaos has a clearly resolved additional association with absorption depth after accounting for the other mapped fields. The regional thermal-inertia association in the 4.25~$\mu$m complex supports a role for the regolith's microphysical properties in CO$_2$ retention and spectral expression. Independent thermophysical constraints in Tara, western Powys, and Annwn Regiones are consistent with comparatively porous regolith \citep{thelen2024subsurface,lange2026thermophysical, howes2026thermal}. Its internal pore surfaces can accommodate adsorbed CO$_2$, potentially strengthening absorption without proportional enrichment of the underlying bulk material \citep{galvez2008trapping,schiltz2024characterization}. Heterogeneous adsorption sites on water ice can also broaden the absorption profile, consistent with the broad, approximately triangular feature in the first principal spectrum, $v^{(1)}$, that is enhanced across the leading-hemisphere chaos regions in the 4.25~$\mu$m band \citep{schiltz2024characterization,bulik2026fizzy}. Weaker absorption where chaos terrain overlaps the trailing-hemisphere electron-irradiation lens may reflect CO$_2$ depletion or changes in its host material, with sulfur implantation and radiolytic chemistry contributing to surface modification \citep{carlson2005distribution,hayes2025insights}. The association with chaos terrain alone cannot distinguish enhanced subsurface supply from surface conditions that favor CO$_2$ retention or strengthen its absorption.}

The effects of these retention and modification mechanisms must first be distinguished from those of endogenous supply before surface observations can inform estimates of the composition and extent of subsurface reservoirs. Further thermophysical measurements, experimental characterization of water-ice spectra, and modeling of volatile retention and the resulting spectral features will help distinguish these contributions. Europa Clipper's complementary imaging with the Europa Imaging System \citep[EIS;][]{turtle2024europa}, spectroscopy with the Mapping Imaging Spectrometer for Europa \citep[MISE;][]{blaney2024mapping}, and temperature measurements with the Europa Thermal Emission Imaging System \citep[E-THEMIS;][]{christensen2024europa} will test these relationships at finer spatial scales and help establish which surface signatures preserve information about their subsurface sources.

\begin{acknowledgments}

We thank Caroline Haslebacher and Tom Nordheim for useful discussions, Sarah Howes for providing thermal inertia maps, and the referees, whose comments strengthened the clarity and impact of this work. G.Y. thanks Yohai Kaspi for his support throughout this work. Part of this work was carried out at the Jet Propulsion Laboratory, California Institute of Technology, under a contract with the National Aeronautics and Space Administration. \copyright 2026. All rights reserved.

\end{acknowledgments}

%
\appendix

\section{Data processing}\label{app:data}

\subsection{Data description}

We analyzed JWST/NIRSpec--IFU observations of Europa from programs
\#1250 (P.I. G. Villanueva), \#4023 and \#9230 (P.I. S. Trumbo). The data comprise four viewing geometries
in each of the G235H/F170LP and G395H/F290LP configurations. The
leading-hemisphere G235H/F170LP observation was obtained under program \#1250 (observation 002, visit 001) on 2022 November 23, while the
corresponding G395H/F290LP observation was obtained under program
\#9230 (observation 001, visit 001) on 2025 February 10. The other three geometries were observed in both configurations under program \#4023 (observations 001--003, visit 001) on 2024 January 10, 2024 September 23, and 2024 September 27. The sub-observer points of
the G395H/F290LP observations were $2.56^\circ$N,
$93.62^\circ$W; $3.21^\circ$N, $154.57^\circ$W;
$2.75^\circ$N, $254.10^\circ$W; and $2.74^\circ$N,
$334.07^\circ$W.

The program \#1250 observation used a two-point small-cycling dither,
with one 268.4-second G235H/F170LP exposure at each position. The
program \#9230 observation used a four-point small-cycling dither, with
an effective G395H/F290LP exposure time of 536.8 seconds per position.
The program \#4023 observations also used four-point small-cycling
dithers, with exposure times of 107.4 seconds per position for
G235H/F170LP and 268.4 seconds per position for G395H/F290LP. All data
were obtained from the Mikulski Archive for Space Telescopes.

We reduced the observations with the custom solar-system pipeline of
King et al.~\citep{king2023custom}, built on the official JWST Calibration
Pipeline.\footnote{The products were generated with JWST Calibration
Pipeline version 2.0.1 and CRDS context
\texttt{jwst\_1550.pmap}.} The reduction included the standard detector
and spectroscopic corrections, ramp fitting, WCS assignment,
flat-fielding, pathloss and photometric corrections, outlier rejection,
and IFU cube construction. Correlated detector noise was removed with
\texttt{NSClean} \citep{rauscher2024nsclean}. Fringe and residual-fringe corrections were skipped, and no separate background subtraction was applied because contemporaneous blank-sky exposures
were unavailable. We did not use the custom despiking or desaturation
products from the solar-system wrapper. For each visit and
grating/filter, we generated Stage~3 IFU cubes spanning the available
readout depths and dither combinations using the \texttt{emsm}
algorithm in the IFU-aligned coordinate system. Because saturation and
dither-dependent artifacts differed among spectral bands, we selected the readout depth and dither set separately for each band using the
coverage and replication tests described below; the retained products
are listed in Table~\ref{tab:readout_dither_selections}.

Readout depth was selected from the wavelength-bin coverage. For each
bin and candidate depth, we calculated the fraction of on-disk spaxels
with finite fluxes, finite positive uncertainties, valid cube-building weights, and no pipeline \texttt{DO\_NOT\_USE} flag. A bin was classified as spatially complete when this fraction reached 90\%, and a readout depth was eligible when at least 90\% of the available bins met this criterion in every geometry. We selected the deepest eligible readout. Individual spaxels were subsequently retained only when their measurements were valid across the full band. This selection balances precision against saturation. Additional reads improve the ramp fit but can invalidate bright portions of the spectrum. The effect was strongest near $2~\mu$m, where the reductions across all groups failed the common geometry coverage criterion, while Group~1 preserved the band. At the remaining wavelengths, all groups retained adequate coverage and greater precision.

Lastly, we tested whether the spatial--spectral structure of the SVD-filtered cube was reproducible across dither positions by withholding each position in turn, recovering the structure from the remaining dithers, and predicting the withheld data. We retained the complete dither set when it adequately reproduced this structure; otherwise, we selected the subset with the strongest cross-validated replication, subject to the criteria described below. The statistic $q_{\rm rep}$ measures the fraction of recoverable variance of the SVD-filtered cube reproduced by these predictions. Program \#1250 provides two leave-one-out tests, in which each dither predicts the other, while each observation in program \#4023 provides four. We retained the complete dither set when $q_{\rm rep}\geq0.10$. If a four-dither set did not meet this threshold, we considered subsets of
at least two positions, retaining one only if it increased $q_{\rm rep}$ and reproduced both the leading spatial pattern, with
median cross-validated correlation $r\geq0.70$, and its spectral shape,
with median absolute correlation $|r|\geq0.90$. Repeating the selection
over the predeclared completeness and replication thresholds gave the
same results.
The selection retained all available dithers except for the
$2.7~\mu$m CO$_2$ band at $153$--$155^\circ$W, for which D2 and D4
formed the replicating subset. The isolated $252^\circ$W
$2.7~\mu$m CO$_2$ mode and $254^\circ$W continuum-II mode did not meet
the replication criterion and were not interpreted separately. Their
data remained in multi-geometry decompositions, where the modes are
constrained jointly by several views. The complete selections are
listed in Table~\ref{tab:readout_dither_selections}.

\begin{table}[h!]
\centering
\scriptsize
\setlength{\tabcolsep}{4.5pt}
\caption{Readout depths and dither sets retained for each band. D1--D4 identify dither positions. Two-fold support applies to the two-dither
sets and four-fold support to the complete four-dither sets. The final column identifies single-view modes that lacked within-view replication and were omitted from isolated interpretation.}
\begin{tabular}{lllccccl}
\toprule
Band & Grating/filter & Readout & $92$--$94^\circ$W & $153$--$155^\circ$W & $252$--$254^\circ$W & $332$--$334^\circ$W & Unsupported singleton \\
\midrule
H$_2$O (2~$\mu$m) & G235H/F170LP & Group~1 & D1+D2 & D1--D4 & D1--D4 & D1--D4 & -- \\
CO$_2$ (2.7~$\mu$m) & G235H/F170LP & all groups & D1+D2 & D2+D4 & D1--D4 & D1--D4 & 252$^\circ$W \\
H$_2$O (3~$\mu$m) & G235H/F170LP & all groups & D1+D2 & D1--D4 & D1--D4 & D1--D4 & -- \\
\addlinespace
Continuum~I  & G395H/F290LP & all groups & D1--D4 & D1--D4 & D1--D4 & D1--D4 & -- \\
H$_2$O Fresnel peak & G395H/F290LP & all groups & D1--D4 & D1--D4 & D1--D4 & D1--D4 & -- \\
Continuum~II  & G395H/F290LP & all groups & D1--D4 & D1--D4 & D1--D4 & D1--D4 & 254$^\circ$W \\
CO$_2$ (4.25~$\mu$m) & G395H/F290LP & all groups & D1--D4 & D1--D4 & D1--D4 & D1--D4 & -- \\
\bottomrule
\end{tabular}
\label{tab:readout_dither_selections}
\end{table}

\subsection{Spaxel-level surface geometry}

For each reduced cube, the JWST WCS and SPICE kernels provided the
initial disk scale and sub-observer and sub-solar geometries. The
predicted disk centers were displaced from Europa's measured flux
centroids by $\mathcal{O}(2~{\rm spaxels})$. We retained the
SPICE-derived viewing geometry and apparent radius, but recentered each
disk on the centroid of the spectrally collapsed cube. Independent limb
fits recovered centers within approximately $0.1$ spaxels of the flux
centroids for every retained cube, supporting this correction without
an additional fitted centroid parameter.

Using the corrected center and apparent radius, we converted detector
positions into normalized disk coordinates and assigned each on-disk
spaxel a line-of-sight coordinate under a spherical-disk approximation.
We applied the measured roll angle, rotated into the SPICE-derived
sub-observer frame, and recomputed the planetocentric latitude, west
longitude, limb distance, incidence angle, emission angle, and phase
angle. The sub-solar direction was fixed by the nominal incidence angle
backplane. These backplanes were written to the navigation-corrected FITS products and used throughout the analysis.

\subsection{Reflectance calibration and spectral rectification}

From each navigation-corrected cube, we retained the valid on-disk
spaxels and applied the same mask to the uncertainty cube. We converted
the calibrated spectral radiance in each spaxel to a radiance factor,
$I/F$, using solar spectral irradiance calculated with the Planetary
Spectrum Generator  \citep[PSG;\footnote{\url{https://psg.gsfc.nasa.gov/}}][]{villanueva2018planetary}. For each observation, the irradiance was
evaluated at Europa's SPICE-derived heliocentric distance.

\begin{figure}[t!]
\centering
\includegraphics[width=\textwidth,keepaspectratio]{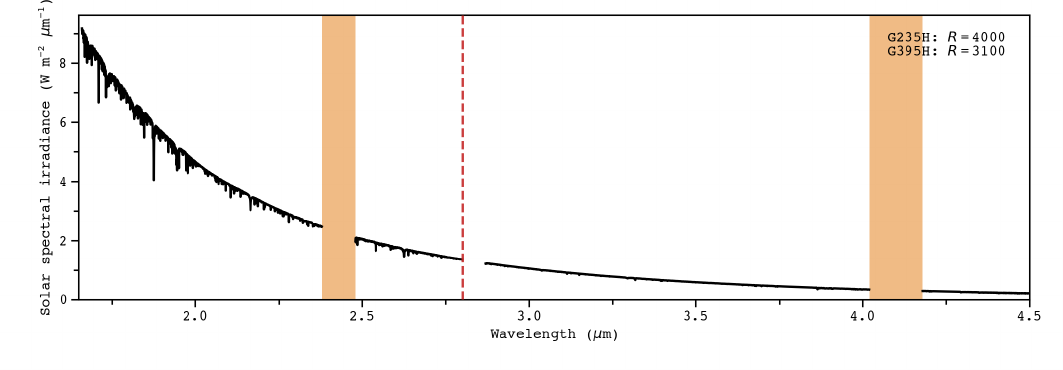}
\caption{PSG solar spectral irradiance at Europa's mean heliocentric
distance, convolved with the effective NIRSpec line-spread functions
derived from the leading-hemisphere observation. We adopt $R=4000$ for
G235H/F170LP and $R=3100$ for G395H/F290LP. The dashed red line marks the transition between gratings, and the orange intervals denote the
NRS1--NRS2 detector gaps.}
\label{fig:psg_spectrum}
\end{figure}

Before calibration, the PSG spectrum was matched to the effective
spectral response of the observations. We convolved and registered it
separately over the NRS1 and NRS2 detector segments using the effective
line-spread functions and wavelength registrations inferred from the
leading-hemisphere observation. We adopted $R=4000$ for
G235H/F170LP and $R=3100$ for G395H/F290LP, where
$R=\lambda/\Delta\lambda$ (Figure~\ref{fig:psg_spectrum}). Separate
treatment of the detector segments preserves their wavelength
registrations and avoids interpolation across the NRS1--NRS2 gaps.

Each Europa spectrum was divided by the corresponding convolved,
registered, and distance-scaled PSG spectrum. The same
wavelength-dependent conversion was applied to its pipeline uncertainty.
The observational uncertainties were propagated through the
calibration, while the PSG spectrum, wavelength registration, and
effective resolving powers were treated as fixed. The calibrated
science and uncertainty cubes were stored in units of $I/F$. Spectra
with the same grating/filter and readout selection were then
interpolated onto a common wavelength grid for joint decomposition.

The broad H$_2$O and continuum-sensitive bands were analyzed over
their native bandpasses: 1.90--2.20~$\mu$m for the $2~\mu$m H$_2$O
band, 2.705--3.10~$\mu$m for the short-wavelength wing of the
$3~\mu$m H$_2$O fundamental, 3.05--3.25~$\mu$m for the H$_2$O
Fresnel peak, and 2.89--3.05~$\mu$m and 3.76--4.00~$\mu$m for the two
continuum bands.

For the narrower CO$_2$ bands, we removed the local continuum before
decomposition. A second-order polynomial, $C(\lambda)$, was fitted
independently to each spaxel spectrum using adjacent continuum windows,
and the rectified spectrum was
\begin{equation}
R_{\rm rect}(\lambda)
=
\frac{R(\lambda)}{C(\lambda)}.
\label{eq:rectified_reflectance}
\end{equation}
This normalization suppresses the broad continuum while retaining the
relative depth and wavelength-dependent morphology of the absorption.
It was applied to the 2.693--2.700~$\mu$m CO$_2$ band using continuum
windows at 2.65--2.68~$\mu$m and 2.71--2.78~$\mu$m, and to the
4.20--4.30~$\mu$m CO$_2$ complex using windows at
4.19--4.20~$\mu$m, 4.30--4.375~$\mu$m, and
4.39--4.46~$\mu$m.

\subsection{Flattened matrix form}

The band-specific cubes described above were cast into matrix form before
decomposition. For each spectral band, the two-dimensional IFU grid was
flattened into a one-dimensional spaxel index,
\begin{equation}
k = i_{\rm row}\, n_{\rm col} + i_{\rm col},
\label{eq:flattening}
\end{equation}
where $(i_{\rm row},i_{\rm col})$ denotes the detector position and
$n_{\rm col}$ is the number of detector columns. The resulting matrix,
$S\in\mathbb{R}^{m\times n}$, contains one spaxel spectrum per row and is
decomposed by SVD into spatial modes $u^{(i)}$, principal spectra $v^{(i)}$,
and singular values ordered by decreasing variance. A detailed description and a schematic illustration of this construction are given in
Yoffe and Shahaf~\citep{yoffe2026spectral}.

We assess the stability of the retained first modes using the
Davis--Kahan--Wedin perturbation bound described in Appendix~B of
Yoffe and Shahaf~\citep{yoffe2026spectral}, propagating the spectral uncertainties into an
upper bound on their noise-induced rotation. Table~
\ref{tab:u1_noise_stability_max_nonsaturated_single_view} reports, for each band, the largest retained bound among the four individual viewing
geometries. All retained first modes satisfy $\max(\sin\Theta)<0.9$; the only saturated bound occurs for the 2.7~$\mu$m CO$_2$ band in the
trailing-hemisphere view, for which the first mode is not retained.

\begin{table}[h!]
\centering
\scriptsize
\caption{Maximum retained first-mode SVD perturbation bound among the individual viewing geometries for each band. Unsupported single-view products and views with $\sin\Theta\geq0.9$ are excluded; each row reports the remaining view with the largest uncapped $\sin\Theta$. Bounds use 200 propagated-noise realizations and the calibrated, SVD-filtered production inputs.}
\begin{tabular}{llrrrrrr}
\toprule
Band & Maximum retained geometry & $\hat{\sigma}_\star$ & $\delta_{01}$ & $\delta_{12}$ & $\|E\|$ & $\sin\Theta$ & $\Theta$ (deg) \\
\midrule
H$_2$O (2~$\mu$m) & 92$^\circ$W & 0.00261 & 35.13333 & 1.46915 & 0.03637 $\pm$ $7.492\times10^{-4}$ & 0.0495 & 2.84 \\
CO$_2$ (2.7~$\mu$m) & 92$^\circ$W & $5.464\times10^{-4}$ & 1.84156 & 0.01501 & 0.00404 $\pm$ $2.001\times10^{-4}$ & 0.5375 & 32.52 \\
H$_2$O (3~$\mu$m) & 92$^\circ$W & $4.874\times10^{-4}$ & 2.64902 & 0.29010 & 0.00421 $\pm$ $1.487\times10^{-4}$ & 0.0290 & 1.66 \\
Continuum~I  & 94$^\circ$W & $1.212\times10^{-4}$ & 0.87744 & 0.01675 & 0.00121 $\pm$ $3.569\times10^{-5}$ & 0.1442 & 8.29 \\
H$_2$O Fresnel peak & 94$^\circ$W & $9.853\times10^{-5}$ & 1.95925 & 0.03571 & 0.00124 $\pm$ $2.885\times10^{-5}$ & 0.0697 & 4.00 \\
Continuum~II  & 94$^\circ$W & $2.147\times10^{-4}$ & 3.28847 & 0.05243 & 0.00291 $\pm$ $5.588\times10^{-5}$ & 0.1109 & 6.37 \\
CO$_2$ (4.25~$\mu$m) & 254$^\circ$W & $7.334\times10^{-5}$ & 0.92550 & 0.00292 & $7.941\times10^{-4}$ $\pm$ $2.075\times10^{-5}$ & 0.5435 & 32.92 \\
\bottomrule
\end{tabular}
\label{tab:u1_noise_stability_max_nonsaturated_single_view}
\end{table}

\phantomsection
\section{Surface maps and their projection onto IFU spaxels}\label{app:process_map_projection}

To compare the SVD-derived spatial modes with independent surface fields, we
projected each global map into the flux-centered detector geometry used for the
spectral matrices. For observing geometry $g$, the corrected navigation maps
each position $(\tilde{i},\tilde{j})$ on an oversampled detector grid to a
planetocentric latitude and west longitude,
\[
(\phi,\lambda)
=
\Pi_g(\tilde{i},\tilde{j}).
\]
Sampling the global map $M(\phi,\lambda)$ at these coordinates gives the
detector-plane projection
\begin{equation}
M_g(\tilde{i},\tilde{j})
=
M\!\left[\Pi_g(\tilde{i},\tilde{j})\right],
\end{equation}
defined within Europa's projected disk.

\begin{figure}[h!]
\centering
\rotatebox[origin=c]{0}{\includegraphics[width=\textwidth,keepaspectratio]{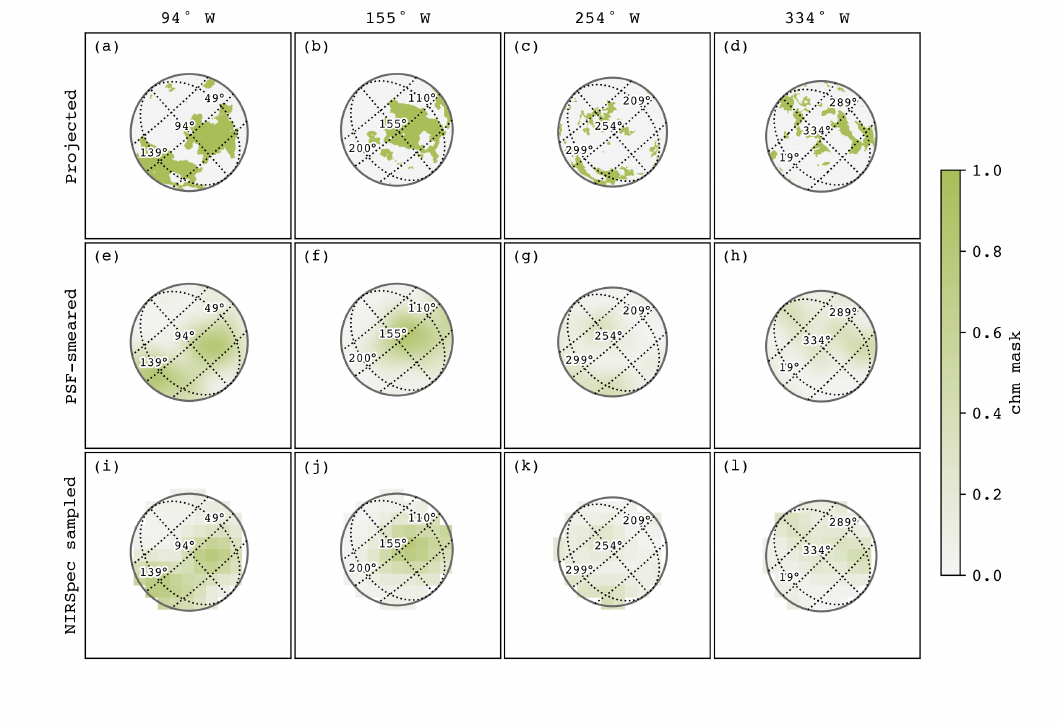}}
\caption{Projection of the mottled-chaos material mask, \texttt{chm}, into the four NIRSpec viewing geometries used in this work. Panels (a)--(d) show the high-resolution binary mask projected onto Europa's visible disk ($M\!\left[\Pi_g(\tilde{i},\tilde{j})\right]$) for sub-observer longitudes of 94$^\circ$W, 155$^\circ$W, 254$^\circ$W, and 334$^\circ$W, respectively. Panels (e)--(h) show the corresponding projections convolved with a 3.5~$\mu$m PSF, $M_{g,b}(\tilde{i},\tilde{j})$. Panels (i)--(l) show these maps after averaging onto the native IFU grid. The resulting values, $p_{g,b,k}$, represent the fractional \texttt{chm} contribution to each spaxel after PSF convolution and spaxel averaging.}
     \label{fig_app:jwst_proj_chm}
\end{figure}

For each spectral band, $b$, we convolved the projected map with the
corresponding band-averaged NIRSpec PSF,\footnote{Available as a Python package
at \url{https://github.com/spacetelescope/webbpsf}.} locally normalized over
the on-disk support, and binned the result to the native IFU grid. The value
assigned to native spaxel $k$ is
\begin{equation}
p_{g,b,k}
=
\frac{1}{N_k}
\sum_{(\tilde{i},\tilde{j})\in k}
M_{g,b}(\tilde{i},\tilde{j}),
\end{equation}
where $M_{g,b}$ is the projected and PSF-smoothed map, and the sum includes the
$N_k$ oversampled positions whose centers fall within the spaxel. For Bond
albedo, $p_{g,b,k}$ gives the effective albedo sampled by the IFU. For a binary
chaos mask, it gives the fractional contribution of that unit after
projection, PSF convolution, and IFU sampling. Figure~\ref{fig_app:jwst_proj_chm} illustrates this procedure for the mottled-chaos (\texttt{chm}) surface map.

\phantomsection
\section{Linear photometric fit}\label{app:u0_photometric_fit}

For each band and geometry stack, we fit the zeroth spatial mode with the same
empirical photometric model. Over the retained illuminated spaxels, the
response is
\[
y=\log u^{(0)},
\]
and is modeled as
\begin{equation}
y
=
X\beta
+
\epsilon,
\label{eq:u0_photometric_model}
\end{equation}
where the columns of $X$ are an intercept, the phase angle $\psi$,
$\log\mu_0$, and $\log\mu$. Here, $i$ and $e$ are the solar-incidence and
observer-emission angles, respectively, with $\mu_0=\cos i$ and $\mu=\cos e$.

The coefficients are estimated by weighted least squares,
\begin{equation}
\hat{\beta}
=
\left(
X^{\mathsf T}WX
\right)^{-1}
X^{\mathsf T}Wy,
\end{equation}
with diagonal weights $W_{kk}=\sigma_{y,k}^{-2}$. We approximate the relative
uncertainty of the zeroth-mode amplitude from the propagated spectral
uncertainties,
\begin{equation}
\sigma_{y,k}
\simeq
\frac{1}{|u^{(0)}_k|}
\left(
\sum_{\lambda\in b}
\sigma^2_{S,k\lambda}
\right)^{1/2},
\end{equation}
where $\sigma_{S,k\lambda}$ is the propagated $1\sigma$ uncertainty from the
pipeline IFU variance products. This conservative approximation assigns the
full band-integrated spectral uncertainty to the zeroth-mode amplitude, and is
used only to estimate relative precision in the fit.
The fitted geometry-dependent component and residual zeroth-mode structure are
\begin{equation}
P
=
X\hat{\beta},
\qquad
r^{(0)}
=
\log u^{(0)}-P.
\label{eq:u0_photometric_residual}
\end{equation}
We refer to $r^{(0)}$ as $u^{(0)}-P$, the component of the zeroth spatial mode
not reproduced by the empirical photometric model.

\begin{figure}[b!]
\centering
\rotatebox[origin=c]{0}{\includegraphics[width=\textwidth,keepaspectratio]{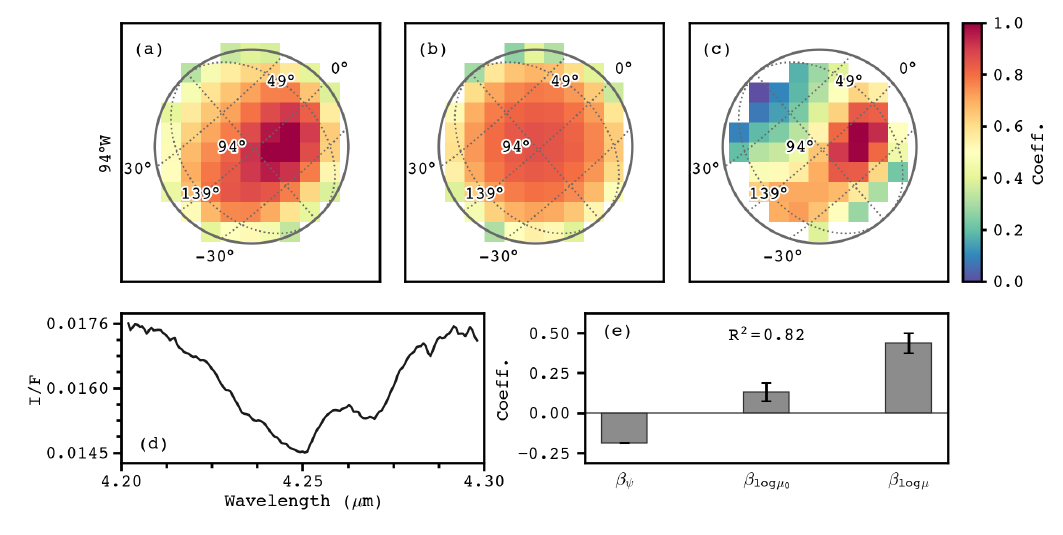}}
\caption{Empirical photometric correction of the zeroth spatial mode for the
$\sim4.25~\mu$m CO$_2$ absorption complex in the leading-hemisphere geometry.
Panels (a) and (b) show the observed $u^{(0)}$ map and the fitted
geometry-dependent component, $\exp(P)$, respectively, normalized to unity.
Panel (c) shows the residual multiplicative structure,
$\exp[\log u^{(0)}-P]$, after masking limb spaxels not fully contained within
the projected disk. Panel (d) shows the corresponding
$\sigma_0v^{(0)}$ spectrum in $I/F$ units, scaled consistently with the
normalized maps. Panel (e) gives the fitted phase-angle, $\log\mu_0$, and
$\log\mu$ coefficients with their $1\sigma$ uncertainties; the corresponding
$R^2$ is shown above.}
     \label{fig_app:linear_photometry_fit}
\end{figure}

Figure~\ref{fig_app:linear_photometry_fit} illustrates the fit for the
$4.25~\mu$m CO$_2$ absorption complex in the leading-hemisphere geometry. The model
accounts for $R^2=0.82$ of the zeroth-mode variance, leaving a multiplicative
residual concentrated over Tara and Powys Regiones, where enhanced CO$_2$ absorption had been identified \citep{trumbo2023distribution,villanueva2023endogenous,yoffe2026spectral}.
Table~\ref{tab:u0_photometric_fit_r2} gives the corresponding goodness-of-fit
values for all bands and geometry stacks.

\begin{sidewaystable}
\centering
\scriptsize
\setlength{\tabcolsep}{4pt}
\caption{Goodness of fit of the empirical log-linear photometric model applied to the
zeroth spatial mode, $u^{(0)}$, for each spectral band and observing-geometry
combination. Entries give $R^2\pm1\sigma$. For each Monte Carlo realization, the spectral matrix was perturbed independently as
$\epsilon_{k\lambda}\sim\mathcal{N}(0,\sigma_{S,k\lambda}^{2})$, after which the SVD and photometric fit were recomputed. The reported uncertainty is the
standard deviation of the resulting $R^2$ values.}
\begin{tabular}{llccccccc}
\toprule
Geometry & $N_g$ &
H$_2$O 2~$\mu$m &
CO$_2$ at 2.7~$\mu$m &
H$_2$O 3~$\mu$m &
H$_2$O Fresnel Peak &
CO$_2$ at 4.25~$\mu$m &
Continuum~I  &
Continuum~II  \\
\midrule
94$^\circ$W & 1 &
$0.83444 \pm 7.0{\times}10^{-5}$ &
$0.62272 \pm 3.6{\times}10^{-4}$ &
$0.61927 \pm 2.3{\times}10^{-4}$ &
$0.84468 \pm 6.1{\times}10^{-5}$ &
$0.81838 \pm 1.1{\times}10^{-4}$ &
$0.83218 \pm 1.7{\times}10^{-4}$ &
$0.84065 \pm 7.0{\times}10^{-5}$ \\

155$^\circ$W & 1 &
$0.90639 \pm 3.5{\times}10^{-5}$ &
$0.74132 \pm 2.3{\times}10^{-4}$ &
$0.83449 \pm 1.0{\times}10^{-4}$ &
$0.92395 \pm 3.7{\times}10^{-5}$ &
$0.78067 \pm 7.1{\times}10^{-5}$ &
$0.92682 \pm 7.3{\times}10^{-5}$ &
$0.76030 \pm 5.2{\times}10^{-5}$ \\

254$^\circ$W & 1 &
$0.79384 \pm 3.6{\times}10^{-5}$ &
$0.67393 \pm 3.1{\times}10^{-4}$ &
$0.70637 \pm 1.0{\times}10^{-4}$ &
$0.89618 \pm 3.8{\times}10^{-5}$ &
$0.85722 \pm 6.9{\times}10^{-5}$ &
$0.91032 \pm 5.8{\times}10^{-5}$ &
$0.85896 \pm 4.4{\times}10^{-5}$ \\

334$^\circ$W & 1 &
$0.78097 \pm 4.5{\times}10^{-5}$ &
$0.70510 \pm 2.7{\times}10^{-4}$ &
$0.76076 \pm 1.0{\times}10^{-4}$ &
$0.89775 \pm 3.4{\times}10^{-5}$ &
$0.75713 \pm 9.4{\times}10^{-5}$ &
$0.88808 \pm 7.9{\times}10^{-5}$ &
$0.75221 \pm 6.0{\times}10^{-5}$ \\

94+155$^\circ$W & 2 &
$0.85299 \pm 3.9{\times}10^{-5}$ &
$0.69205 \pm 2.0{\times}10^{-4}$ &
$0.73205 \pm 1.3{\times}10^{-4}$ &
$0.86122 \pm 4.5{\times}10^{-5}$ &
$0.76909 \pm 6.6{\times}10^{-5}$ &
$0.81848 \pm 1.0{\times}10^{-4}$ &
$0.77783 \pm 4.2{\times}10^{-5}$ \\

94+254$^\circ$W & 2 &
$0.85444 \pm 3.2{\times}10^{-5}$ &
$0.65026 \pm 2.4{\times}10^{-4}$ &
$0.67575 \pm 1.2{\times}10^{-4}$ &
$0.86416 \pm 3.5{\times}10^{-5}$ &
$0.82168 \pm 6.4{\times}10^{-5}$ &
$0.84620 \pm 8.5{\times}10^{-5}$ &
$0.90210 \pm 2.4{\times}10^{-5}$ \\

94+334$^\circ$W & 2 &
$0.79965 \pm 3.7{\times}10^{-5}$ &
$0.65294 \pm 2.5{\times}10^{-4}$ &
$0.72832 \pm 9.8{\times}10^{-5}$ &
$0.86021 \pm 3.6{\times}10^{-5}$ &
$0.75654 \pm 7.3{\times}10^{-5}$ &
$0.84086 \pm 8.4{\times}10^{-5}$ &
$0.79106 \pm 3.7{\times}10^{-5}$ \\

155+254$^\circ$W & 2 &
$0.87973 \pm 2.3{\times}10^{-5}$ &
$0.73202 \pm 1.5{\times}10^{-4}$ &
$0.68996 \pm 1.1{\times}10^{-4}$ &
$0.90240 \pm 2.7{\times}10^{-5}$ &
$0.79553 \pm 5.9{\times}10^{-5}$ &
$0.82907 \pm 6.1{\times}10^{-5}$ &
$0.86768 \pm 2.5{\times}10^{-5}$ \\

155+334$^\circ$W & 2 &
$0.83592 \pm 3.4{\times}10^{-5}$ &
$0.71462 \pm 1.7{\times}10^{-4}$ &
$0.79218 \pm 6.7{\times}10^{-5}$ &
$0.89238 \pm 2.8{\times}10^{-5}$ &
$0.75120 \pm 6.7{\times}10^{-5}$ &
$0.88931 \pm 5.8{\times}10^{-5}$ &
$0.76388 \pm 3.1{\times}10^{-5}$ \\

254+334$^\circ$W & 2 &
$0.80809 \pm 3.0{\times}10^{-5}$ &
$0.71540 \pm 2.1{\times}10^{-4}$ &
$0.71335 \pm 9.2{\times}10^{-5}$ &
$0.90238 \pm 2.8{\times}10^{-5}$ &
$0.80395 \pm 7.1{\times}10^{-5}$ &
$0.86790 \pm 5.3{\times}10^{-5}$ &
$0.83247 \pm 3.1{\times}10^{-5}$ \\

94+155+254$^\circ$W & 3 &
$0.75856 \pm 2.7{\times}10^{-5}$ &
$0.62674 \pm 1.8{\times}10^{-4}$ &
$0.64367 \pm 9.6{\times}10^{-5}$ &
$0.75640 \pm 3.7{\times}10^{-5}$ &
$0.66720 \pm 5.3{\times}10^{-5}$ &
$0.78836 \pm 7.2{\times}10^{-5}$ &
$0.63306 \pm 3.1{\times}10^{-5}$ \\

94+155+334$^\circ$W & 3 &
$0.79892 \pm 3.1{\times}10^{-5}$ &
$0.68336 \pm 1.9{\times}10^{-4}$ &
$0.73815 \pm 7.8{\times}10^{-5}$ &
$0.84944 \pm 2.9{\times}10^{-5}$ &
$0.74652 \pm 5.0{\times}10^{-5}$ &
$0.83519 \pm 7.1{\times}10^{-5}$ &
$0.69938 \pm 3.2{\times}10^{-5}$ \\

94+254+334$^\circ$W & 3 &
$0.79716 \pm 2.7{\times}10^{-5}$ &
$0.63158 \pm 1.9{\times}10^{-4}$ &
$0.62843 \pm 7.4{\times}10^{-5}$ &
$0.83088 \pm 3.9{\times}10^{-5}$ &
$0.72153 \pm 6.4{\times}10^{-5}$ &
$0.80202 \pm 6.1{\times}10^{-5}$ &
$0.79412 \pm 3.3{\times}10^{-5}$ \\

155+254+334$^\circ$W & 3 &
$0.82786 \pm 1.9{\times}10^{-5}$ &
$0.72182 \pm 1.6{\times}10^{-4}$ &
$0.71013 \pm 7.6{\times}10^{-5}$ &
$0.88314 \pm 2.7{\times}10^{-5}$ &
$0.77638 \pm 5.5{\times}10^{-5}$ &
$0.84453 \pm 4.8{\times}10^{-5}$ &
$0.77815 \pm 3.0{\times}10^{-5}$ \\

94+155+254+334$^\circ$W & 4 &
$0.76324 \pm 2.3{\times}10^{-5}$ &
$0.63703 \pm 1.4{\times}10^{-4}$ &
$0.65333 \pm 8.5{\times}10^{-5}$ &
$0.78696 \pm 2.8{\times}10^{-5}$ &
$0.68030 \pm 5.1{\times}10^{-5}$ &
$0.79986 \pm 4.9{\times}10^{-5}$ &
$0.65147 \pm 3.1{\times}10^{-5}$ \\
\bottomrule
\end{tabular}
\label{tab:u0_photometric_fit_r2}
\end{sidewaystable}

\phantomsection
\section{Controlled surface-map correlations}\label{app:controlled_surface_correlations}

To determine which mapped surface field is most closely associated with each
spatial mode, we compare the mode, $X$, with the projected Bond-albedo field,
$A$, and the projected contributions of mottled and low-relative-brightness
chaos, $C^{(\mathtt{chm})}$ and $C^{(\mathtt{chl})}$, respectively. The surface maps
were projected as described in Appendix~\ref{app:process_map_projection}. All comparisons are evaluated on a common detector-plane footprint. 
When several viewing geometries are fitted jointly, differences in their mean mode amplitudes and map values can produce correlations that reflect between-geometry offsets rather than spatial correspondence within each view. We remove this contribution by centering the spatial mode, and each projected field separately within geometry $j$,
\begin{equation}
\widetilde{Y}_{j}
=
Y_{j}
-
\overline{Y}_{j},
\qquad
Y\in
\left\{
X,\,
A,\,
C^{(\mathtt{chm})},\,
C^{(\mathtt{chl})}
\right\}.
\label{eq:controlled_geometry_centering}
\end{equation}
The centered vectors are then concatenated across the geometry stack, so the
resulting correlations measure spatial variation within the individual views.
This procedure is equivalent to fitting a separate intercept for each
geometry.

We first fit a separate univariate linear regression for each projected field,
\begin{equation}
\widetilde{X}
=
\beta\widetilde{T}
+
\epsilon,
\qquad
R^2
=
\operatorname{corr}^{2}
\left(
\widetilde{X},
\widetilde{T}
\right),
\label{eq:controlled_univariate_fit}
\end{equation}
for
\[
T\in
\left\{
A,\,
C^{(\mathtt{chm})},\,
C^{(\mathtt{chl})}
\right\}.
\]
The three projected fields are first screened using their separate univariate
fits. A field is considered directly associated with the spatial mode when
the 95\% bootstrap interval of its signed correlation excludes zero. If none
satisfies this criterion, the result is reported as \textit{none}.

Among the supported fields, we identify the one with the largest observed
$R^2$, denoted $T_{\rm best}$. Each remaining field, $T_c$, is then compared
with it through
\begin{equation}
\Delta R^2
=
R^2_{\rm best}
-
R^2_c.
\label{eq:controlled_direct_delta_r2}
\end{equation}
A positive value favors $T_{\rm best}$, while its magnitude gives the
difference in spatial-mode variance reproduced by the two complete maps. If
the 95\% bootstrap interval of $\Delta R^2$ excludes zero,
$T_c$ is discarded due to its weaker association. If the interval includes zero,
the two fields cannot be distinguished by their direct fits, and $T_c$ is
retained as a comparable alternative. A single remaining field is reported as
the preferred association; multiple remaining fields proceed to the partial
correlation comparison.
When several fields remain comparable, we test whether one retains a distinct
association after accounting for the covariance among the projected maps. For
candidate field $T$, $\mathbf{Z}_T$ contains the other two fields. Their linear
contributions are removed from both the spatial mode and $T$,
\begin{equation}
\begin{aligned}
\mathcal{R}
\left(
\widetilde{Y}\mid\widetilde{\mathbf{Z}}_T
\right)
&=
\widetilde{Y}
-
\widetilde{\mathbf{Z}}_T
\widetilde{\mathbf{Z}}_T^{+}
\widetilde{Y},\\
R^2_{X,T\mid\mathbf{Z}_T}
&=
\operatorname{corr}^2
\left[
\mathcal{R}
\left(
\widetilde{X}\mid\widetilde{\mathbf{Z}}_T
\right),
\mathcal{R}
\left(
\widetilde{T}\mid\widetilde{\mathbf{Z}}_T
\right)
\right],
\end{aligned}
\label{eq:controlled_residualization}
\end{equation}
where $\widetilde{\mathbf{Z}}_T^{+}$ is the Moore--Penrose pseudoinverse. The partial $R^2$ measures the fraction of the remaining spatial-mode variance associated with $T$ after removing the linear contributions of the other two surface fields from both.
Only fields retained by the direct comparison enter the subsequent selection based on partial correlations. A field is supported when the 95\% bootstrap interval of its
signed partial correlation excludes zero. A single supported field is reported
as the preferred association. If several remain, their partial $R^2$ values
are compared through paired bootstrap differences, and fields that cannot be
distinguished are reported together. If none is supported, the directly
comparable fields remain unresolved.

\phantomsection
\subsection{Bootstrap uncertainty}\label{app:controlled_bootstrap}

We use a paired bootstrap to quantify uncertainty in the fitted surface
associations and determine whether competing fields can be distinguished
within the observed map geometry. In each realization, the spectral errors are
propagated through the factorization, and the recovered spatial modes and
projected maps are resampled together in PSF-sized blocks. The former captures
uncertainty in the recovered modes, while the latter accounts for the finite
number of independent resolution elements and the covariance between
neighboring spaxels.

The PSF sets the spatial covariance scale of both the recovered mode and the
projected surface fields. It consequently determines the size of the spaxel-blocks
used in the spatial resampling and the number of effectively independent
samples within each geometry. For each band, we evaluate the PSF at the
longest sampled wavelength and resample it to the native IFU grid, adopting
the broadest PSF within the band. For normalized PSF samples $h_i$, we
define
\begin{equation}
\begin{aligned}
A_{\rm PSF}
&=
\left(
\sum_i h_i^2
\right)^{-1},\\
R_{\rm block}
&=
\max
\left[
\sqrt{\frac{A_{\rm PSF}}{\pi}},
\,0.75
\right],\\
B_j
&=
\max
\left[
1,\,
\operatorname{round}
\left(
\frac{N_j}{A_{\rm PSF}}
\right)
\right],
\end{aligned}
\label{eq:controlled_bootstrap_blocks}
\end{equation}
where $A_{\rm PSF}$ is the effective PSF area, $R_{\rm block}$ is the radius
of an equivalent circular block in native detector pixels, and $N_j$ is the
number of retained spaxels in geometry $j$. Each candidate block contains the
retained spaxels within $R_{\rm block}$ of one detector position, and blocks containing fewer than $\max[2,\lfloor A_{\rm PSF}/2\rfloor]$ spaxels are excluded. The number of
blocks drawn, $B_j$, approximates the number of independent PSF elements
within the retained footprint.
For bootstrap realization $q$, each entry of the calibrated spectral matrix is
perturbed according to
\begin{equation}
\mathcal{S}^{(q)}_{k\lambda}
=
\mathcal{S}_{k\lambda}
+
\epsilon^{(q)}_{k\lambda},
\qquad
\epsilon^{(q)}_{k\lambda}
\sim
\mathcal{N}
\left(
0,\sigma_{k\lambda}^{2}
\right),
\label{eq:controlled_spectral_perturbation}
\end{equation}
where $\sigma_{k\lambda}$ is the propagated $1\sigma$ uncertainty at spaxel
$k$ and wavelength bin $\lambda$. Perturbations are independent between matrix entries and bootstrap realizations. They are paired across geometry
stacks: within a realization, the same physical cube receives the same
perturbation wherever it appears.

The joint SVD is recomputed for each perturbed geometry stack, and the
recovered modes are aligned in sign with their unperturbed counterparts. For
$u^{(0)}-P$, the photometric model is also refitted to the perturbed zeroth
mode. The projected surface fields remain fixed.
Each spectral perturbation is paired with one moving-block resampling. In each
of the $N_{\rm boot}=2{,}000$ realizations, $B_j$ blocks are drawn with
replacement from every geometry. The perturbed spatial mode and all three
surface fields are sampled with the same blocks, preserving their spatial
correspondence. Repeated and overlapping spaxels are retained. Within a given
realization, the same physical geometry receives the same block draw in every
geometry stack containing it. The resampled vectors are centered within each
geometry and then concatenated across the stack.

For each realization, we recompute the signed direct correlations and their
$R^2$ values, the signed partial correlations and partial $R^2$ values, and
all paired differences are used at each stage of the comparison. The 2.5th and
97.5th percentiles define the 95\% bootstrap intervals. Because the candidate
fields are evaluated within the same realization, their separation is
determined from the paired distributions of their differences rather than
from the overlap of separately estimated intervals.

For an observed paired difference, $\Delta_{\rm obs}$, we estimate its
separation from zero as
\begin{equation}
\begin{aligned}
p_{\Delta}
&=
\min
\left[
1,\,
\frac{2(n_{\rm opp}+1)}
{N_{\rm boot}+1}
\right],\\
Z_{\Delta}
&=
\Phi^{-1}
\left(
1-\frac{p_{\Delta}}{2}
\right),
\end{aligned}
\label{eq:controlled_bootstrap_significance}
\end{equation}
where $n_{\rm opp}$ is the number of realizations in which the paired
difference has the sign opposite to $\Delta_{\rm obs}$, and $\Phi$ is the
standard normal cumulative distribution. The reported $|Z_{\Delta}|$ is the
Gaussian-equivalent separation of the paired bootstrap distribution from zero.
The same realizations define, for each field, the fraction in which it attains
the largest direct $R^2$. These winner probabilities quantify the stability of
the field ranking, while the final assignment follows the interval-based
criteria above.

The results for $u^{(1)}$ are reported in Tables~\ref{tab:controlled_surface_g235h} and~\ref{tab:controlled_surface_g395h}, and those for $u^{(0)}-P$ in
Tables~\ref{tab:controlled_surface_u0_minus_p_g235h} and
\ref{tab:controlled_surface_u0_minus_p_g395h}. Each entry gives the retained
association, followed by the largest direct $R^2$, the relevant $\Delta R^2$,
and its paired-bootstrap $|Z|$. For a unique assignment, the reported contrast
is the direct best-versus-runner-up difference, $\Delta R^2$. For a
two-field assignment, it is the weakest retained-versus-excluded contrast at the stage at which the assignment is resolved. The
statistic $|Z|$ quantifies the stability of the preference between competing
fields, not the significance of the direct association. A $u^{(0)}-P$ map may
correlate strongly with one field and yield a large $R^2$, yet have $|Z|<1$ if
another field fits comparably well or their ranking changes across bootstrap
realizations. Such cases indicate ambiguous attribution after removal of the
photometric component, rather than an absence of coherent spatial structure.
Separation statistics are not reported for \textit{none} or \textit{all}.
Full bootstrap intervals, pairwise comparisons, winner probabilities, and
resolution stages are provided in the machine-readable tables.

\begin{table*}[t!]
\centering
\scriptsize
\caption{Surface-map associations of the first spatial mode, $u^{(1)}$, for the G235H/F170LP bands. Each cell lists the retained surface-field assignment, the largest direct $R^2$, the relevant separation $\Delta R^2$, and its paired bootstrap, $|Z_\Delta|$. For a unique assignment, $\Delta R^2$ is the difference between the largest and second-largest direct $R^2$. For a two-field assignment, $\Delta R^2$ is the weakest retained-versus-excluded contrast at the decision stage. A two-field label denotes statistically unresolved alternatives, not simultaneous physical associations. Separation statistics are omitted for \textit{none} and \textit{all}; an en dash indicates that a geometry stack is excluded.}
\begin{tabular}{lccc}
\toprule
Observing geometry &
H$_2$O (2~$\mu$m) &
CO$_2$ (2.7~$\mu$m) &
H$_2$O (3~$\mu$m) \\
\midrule
92$^\circ$W &
\surfacecell{\texttt{chm}}{0.59}{0.41}{2.35} &
\surfacecell{\texttt{chm}}{0.67}{0.48}{>3} &
\surfacecell{\texttt{chm}}{0.78}{0.54}{2.75} \\

153$^\circ$W &
\surfacecell{$A$}{0.86}{0.73}{2.97} &
\surfacecell{\texttt{chm}/$A$}{0.47}{0.47}{2.04} &
\surfacecell{$A$}{0.57}{0.35}{1.47} \\

252$^\circ$W &
\surfacecell{$A$}{0.91}{0.33}{>3} &
-- &
\surfacecell{$A$}{0.59}{0.45}{2.70} \\

332$^\circ$W &
\surfacecell{\texttt{chl}/$A$}{0.83}{0.25}{1.03} &
\surfacecell{\texttt{chl}}{0.26}{0.15}{1.15} &
\surfacecell{\texttt{chl}}{0.66}{0.17}{1.90} \\

92+153$^\circ$W &
\surfacecell{$A$}{0.55}{0.39}{1.72} &
\surfacecell{\texttt{chm}}{0.58}{0.41}{2.88} &
\surfacecell{\texttt{chm}/$A$}{0.42}{0.09}{<1} \\

92+252$^\circ$W &
\surfacecell{$A$}{0.64}{0.45}{>3} &
\surfacecell{\texttt{chm}}{0.59}{0.55}{>3} &
\surfacecell{$A$}{0.65}{0.48}{2.75} \\

92+332$^\circ$W &
\surfacecell{\texttt{chl}/$A$}{0.68}{0.01}{<1} &
\surfacecell{\texttt{chm}}{0.52}{0.43}{2.81} &
\surfacecell{\texttt{chl}/$A$}{0.47}{0.19}{<1} \\

153+252$^\circ$W &
\surfacecell{$A$}{0.86}{0.73}{>3} &
\surfacecell{\texttt{chm}/$A$}{0.43}{0.06}{<1} &
\surfacecell{$A$}{0.66}{0.60}{>3} \\

153+332$^\circ$W &
\surfacecell{$A$}{0.84}{0.44}{2.81} &
\surfacecell{\texttt{chm}/$A$}{0.36}{0.14}{1.81} &
\surfacecell{$A$}{0.54}{0.28}{1.80} \\

252+332$^\circ$W &
\surfacecell{$A$}{0.84}{0.17}{>3} &
\surfacecell{\texttt{chl}}{0.17}{0.08}{1.03} &
\surfacecell{$A$}{0.50}{0.12}{1.39} \\

92+153+252$^\circ$W &
\surfacecell{$A$}{0.71}{0.65}{>3} &
\surfacecell{\texttt{chm}}{0.55}{0.47}{>3} &
\surfacecell{$A$}{0.59}{0.39}{2.61} \\

92+153+332$^\circ$W &
\surfacecell{$A$}{0.72}{0.47}{>3} &
\surfacecell{\texttt{chm}}{0.51}{0.38}{>3} &
\surfacecell{$A$}{0.50}{0.34}{2.54} \\

92+252+332$^\circ$W &
\surfacecell{$A$}{0.75}{0.26}{>3} &
\surfacecell{\texttt{chm}}{0.47}{0.41}{>3} &
\surfacecell{$A$}{0.53}{0.24}{2.88} \\

153+252+332$^\circ$W &
\surfacecell{$A$}{0.84}{0.45}{>3} &
\surfacecell{\texttt{chm}/$A$}{0.32}{0.09}{1.73} &
\surfacecell{$A$}{0.56}{0.35}{>3} \\

92+153+252+332$^\circ$W &
\surfacecell{$A$}{0.77}{0.46}{>3} &
\surfacecell{\texttt{chm}}{0.48}{0.39}{>3} &
\surfacecell{$A$}{0.55}{0.39}{>3} \\

\bottomrule
\end{tabular}
\label{tab:controlled_surface_g235h}
\end{table*}

\begin{table*}[t!]
\centering
\scriptsize
\caption{Surface-map associations of the first spatial mode, $u^{(1)}$, for the G395H/F290LP bands, formatted as in Table~\ref{tab:controlled_surface_g235h}. The bands are ordered by increasing wavelength.}
\begin{tabular}{lcccc}
\toprule
Observing geometry &
Continuum~I  &
H$_2$O Fresnel peak &
Continuum~II  &
CO$_2$ (4.25~$\mu$m) \\
\midrule
94$^\circ$W &
\surfacecell{\texttt{chm}}{0.56}{0.40}{1.77} &
\surfacecell{\texttt{chm}}{0.31}{0.13}{<1} &
\surfacecell{\texttt{chm}}{0.49}{0.36}{1.84} &
\surfacecell{\texttt{chm}}{0.63}{0.48}{2.48} \\

155$^\circ$W &
\surfacecell{$A$}{0.75}{0.63}{2.88} &
\surfacecell{\texttt{chm}}{0.72}{0.49}{1.95} &
\surfacecell{$A$}{0.82}{0.75}{>3} &
\surfacecell{\texttt{chm}/$A$}{0.36}{0.50}{1.53} \\

254$^\circ$W &
\surfacecell{$A$}{0.81}{0.26}{1.85} &
\surfacecell{$A$}{0.76}{0.27}{1.92} &
-- &
none\quad $0.20$ \\

334$^\circ$W &
\surfacecell{\texttt{chl}/$A$}{0.86}{0.20}{1.59} &
\surfacecell{\texttt{chl}}{0.87}{0.12}{1.58} &
\surfacecell{\texttt{chl}/$A$}{0.74}{0.35}{2.02} &
none\quad $0.03$ \\

94+155$^\circ$W &
\surfacecell{$A$}{0.57}{0.52}{2.88} &
\surfacecell{\texttt{chm}}{0.49}{0.39}{2.33} &
\surfacecell{$A$}{0.52}{0.42}{1.86} &
\surfacecell{\texttt{chm}/$A$}{0.44}{0.24}{1.99} \\

94+254$^\circ$W &
\surfacecell{$A$}{0.66}{0.33}{2.17} &
\surfacecell{\texttt{chm}/$A$}{0.38}{0.33}{2.31} &
\surfacecell{\texttt{chm}}{0.30}{0.01}{<1} &
\surfacecell{\texttt{chm}}{0.50}{0.44}{2.97} \\

94+334$^\circ$W &
\surfacecell{\texttt{chl}/$A$}{0.76}{0.19}{1.79} &
\surfacecell{\texttt{chl}}{0.66}{0.19}{2.27} &
\surfacecell{\texttt{chm}}{0.41}{0.12}{<1} &
\surfacecell{\texttt{chm}}{0.16}{0.15}{1.16} \\

155+254$^\circ$W &
\surfacecell{$A$}{0.73}{0.60}{>3} &
\surfacecell{\texttt{chm}/$A$}{0.46}{0.46}{2.27} &
\surfacecell{$A$}{0.59}{0.56}{>3} &
all\quad $0.27$ \\

155+334$^\circ$W &
\surfacecell{$A$}{0.78}{0.41}{2.54} &
\surfacecell{\texttt{chl}/$A$}{0.53}{-0.13}{<1} &
\surfacecell{$A$}{0.57}{0.44}{2.61} &
none\quad $0.08$ \\

254+334$^\circ$W &
\surfacecell{$A$}{0.82}{0.13}{1.86} &
\surfacecell{\texttt{chl}/$A$}{0.76}{0.10}{<1} &
\surfacecell{\texttt{chl}/$A$}{0.59}{0.22}{1.68} &
none\quad $0.01$ \\

94+155+254$^\circ$W &
\surfacecell{$A$}{0.67}{0.57}{>3} &
\surfacecell{\texttt{chm}/$A$}{0.32}{0.43}{>3} &
\surfacecell{$A$}{0.49}{0.47}{2.41} &
\surfacecell{\texttt{chm}}{0.40}{0.30}{2.39} \\

94+155+334$^\circ$W &
\surfacecell{$A$}{0.74}{0.44}{2.88} &
\surfacecell{\texttt{chl}/$A$}{0.46}{-0.18}{1.33} &
\surfacecell{$A$}{0.50}{0.42}{>3} &
\surfacecell{\texttt{chm}}{0.20}{0.17}{1.26} \\

94+254+334$^\circ$W &
\surfacecell{$A$}{0.77}{0.19}{1.89} &
\surfacecell{\texttt{chl}/$A$}{0.57}{-0.07}{<1} &
\surfacecell{$A$}{0.43}{0.17}{1.38} &
\surfacecell{\texttt{chm}}{0.14}{0.13}{1.37} \\

155+254+334$^\circ$W &
\surfacecell{$A$}{0.77}{0.38}{2.97} &
\surfacecell{\texttt{chl}/$A$}{0.58}{-0.18}{1.14} &
\surfacecell{$A$}{0.51}{0.39}{2.81} &
none\quad $0.08$ \\

94+155+254+334$^\circ$W &
\surfacecell{$A$}{0.74}{0.40}{>3} &
\surfacecell{$A$}{0.47}{0.03}{<1} &
\surfacecell{$A$}{0.48}{0.40}{>3} &
\surfacecell{\texttt{chm}}{0.19}{0.16}{1.65} \\

\bottomrule
\end{tabular}
\label{tab:controlled_surface_g395h}
\end{table*}

\begin{table}[h!]
\centering
\scriptsize
\caption{
Surface-map associations of the photometry-corrected zeroth spatial mode, $u^{(0)}-P$, for the G235H/F170LP bands, formatted as in Table~\ref{tab:controlled_surface_g235h}. The bands are ordered by increasing wavelength.}
\begin{tabular}{lccc}
\toprule
Observing geometry &
H$_2$O (2~$\mu$m) &
CO$_2$ (2.7~$\mu$m) &
H$_2$O (3~$\mu$m) \\
\midrule
92$^\circ$W &
\surfacecell{\texttt{chm}}{0.68}{0.40}{1.39} &
\surfacecell{\texttt{chm}/$A$}{0.74}{-0.02}{<1} &
\surfacecell{\texttt{chm}}{0.75}{0.45}{1.74} \\

153$^\circ$W &
\surfacecell{\texttt{chm}}{0.23}{0.01}{<1} &
\surfacecell{\texttt{chm}}{0.29}{0.00}{<1} &
\surfacecell{\texttt{chl}}{0.28}{0.09}{<1} \\

252$^\circ$W &
\surfacecell{$A$}{0.33}{0.22}{1.06} &
-- &
\surfacecell{$A$}{0.28}{0.23}{1.11} \\

332$^\circ$W &
\surfacecell{\texttt{chm}}{0.23}{0.12}{<1} &
none\quad $0.23$ &
none\quad $0.25$ \\

92+153$^\circ$W &
\surfacecell{\texttt{chm}/$A$}{0.43}{0.07}{<1} &
all\quad $0.48$ &
all\quad $0.33$ \\

92+252$^\circ$W &
\surfacecell{$A$}{0.32}{0.00}{<1} &
\surfacecell{$A$}{0.40}{0.06}{<1} &
\surfacecell{\texttt{chm}/$A$}{0.44}{0.04}{<1} \\

92+332$^\circ$W &
\surfacecell{\texttt{chm}/$A$}{0.20}{0.15}{1.83} &
\surfacecell{\texttt{chm}/$A$}{0.28}{0.20}{2.02} &
\surfacecell{\texttt{chm}/$A$}{0.30}{0.23}{1.14} \\

153+252$^\circ$W &
\surfacecell{\texttt{chm}/$A$}{0.22}{0.11}{<1} &
\surfacecell{$A$}{0.39}{0.28}{1.21} &
\surfacecell{$A$}{0.51}{0.43}{1.65} \\

153+332$^\circ$W &
none\quad $0.10$ &
\surfacecell{$A$}{0.20}{0.19}{<1} &
\surfacecell{$A$}{0.14}{0.13}{<1} \\

252+332$^\circ$W &
\surfacecell{$A$}{0.15}{0.06}{<1} &
\surfacecell{\texttt{chl}/$A$}{0.22}{0.17}{1.09} &
\surfacecell{\texttt{chl}/$A$}{0.34}{0.30}{1.98} \\

92+153+252$^\circ$W &
\surfacecell{\texttt{chm}/$A$}{0.29}{0.16}{1.54} &
\surfacecell{\texttt{chm}/$A$}{0.35}{0.12}{<1} &
\surfacecell{\texttt{chm}/$A$}{0.45}{0.11}{<1} \\

92+153+332$^\circ$W &
\surfacecell{\texttt{chm}/$A$}{0.18}{0.05}{<1} &
\surfacecell{\texttt{chm}/$A$}{0.24}{0.02}{<1} &
\surfacecell{$A$}{0.25}{0.09}{<1} \\

92+252+332$^\circ$W &
\surfacecell{$A$}{0.17}{0.05}{<1} &
\surfacecell{$A$}{0.26}{0.05}{<1} &
\surfacecell{$A$}{0.38}{0.14}{<1} \\

153+252+332$^\circ$W &
\surfacecell{$A$}{0.14}{0.11}{1.10} &
\surfacecell{$A$}{0.27}{0.22}{1.46} &
\surfacecell{$A$}{0.36}{0.23}{1.50} \\

92+153+252+332$^\circ$W &
\surfacecell{\texttt{chm}/$A$}{0.15}{0.04}{<1} &
\surfacecell{\texttt{chm}/$A$}{0.28}{0.01}{<1} &
\surfacecell{$A$}{0.37}{0.23}{1.49} \\

\bottomrule
\end{tabular}
\label{tab:controlled_surface_u0_minus_p_g235h}
\end{table}

\begin{table}[h!]
\centering
\scriptsize
\caption{Surface-map associations of the photometry-corrected zeroth spatial mode, $u^{(0)}-P$, for the G395H/F290LP bands, formatted as in Table~\ref{tab:controlled_surface_g235h}. The bands are ordered by increasing wavelength.}
\begin{tabular}{lcccc}
\toprule
Observing geometry &
Cont. I ($\zeta$) &
H$_2$O Fresnel peak &
Cont. II ($\eta$) &
CO$_2$ (4.25~$\mu$m) \\
\midrule
94$^\circ$W &
\surfacecell{\texttt{chm}}{0.16}{0.07}{<1} &
none\quad $0.24$ &
\surfacecell{\texttt{chm}}{0.73}{0.34}{1.39} &
\surfacecell{\texttt{chm}/$A$}{0.78}{-0.06}{<1} \\

155$^\circ$W &
none\quad $0.15$ &
none\quad $0.01$ &
none\quad $0.33$ &
none\quad $0.34$ \\

254$^\circ$W &
none\quad $0.05$ &
none\quad $0.04$ &
-- &
none\quad $0.21$ \\

334$^\circ$W &
none\quad $0.07$ &
none\quad $0.05$ &
none\quad $0.16$ &
none\quad $0.19$ \\

94+155$^\circ$W &
none\quad $0.15$ &
none\quad $0.12$ &
\surfacecell{\texttt{chm}}{0.48}{0.18}{1.09} &
\surfacecell{\texttt{chl}}{0.39}{0.05}{<1} \\

94+254$^\circ$W &
\surfacecell{\texttt{chm}/$A$}{0.17}{0.04}{<1} &
none\quad $0.03$ &
\surfacecell{$A$}{0.37}{0.06}{<1} &
\surfacecell{$A$}{0.42}{0.09}{<1} \\

94+334$^\circ$W &
\surfacecell{\texttt{chl}/$A$}{0.18}{0.15}{<1} &
none\quad $0.10$ &
\surfacecell{\texttt{chm}/$A$}{0.13}{0.07}{1.01} &
\surfacecell{\texttt{chm}/$A$}{0.24}{0.07}{<1} \\

155+254$^\circ$W &
\surfacecell{$A$}{0.46}{0.33}{1.44} &
none\quad $0.09$ &
\surfacecell{$A$}{0.12}{0.00}{<1} &
\surfacecell{$A$}{0.39}{0.31}{<1} \\

155+334$^\circ$W &
none\quad $0.03$ &
\surfacecell{\texttt{chm}}{0.10}{0.09}{<1} &
none\quad $0.08$ &
none\quad $0.09$ \\

254+334$^\circ$W &
all\quad $0.34$ &
none\quad $0.02$ &
none\quad $0.07$ &
\surfacecell{\texttt{chl}/$A$}{0.28}{0.22}{1.90} \\

94+155+254$^\circ$W &
\surfacecell{$A$}{0.37}{0.30}{1.73} &
none\quad $0.07$ &
\surfacecell{\texttt{chm}}{0.28}{0.14}{<1} &
\surfacecell{$A$}{0.38}{0.19}{<1} \\

94+155+334$^\circ$W &
\surfacecell{$A$}{0.14}{0.12}{1.06} &
\surfacecell{\texttt{chm}}{0.12}{0.11}{<1} &
\surfacecell{\texttt{chm}}{0.15}{0.08}{<1} &
\surfacecell{$A$}{0.18}{0.08}{<1} \\

94+254+334$^\circ$W &
\surfacecell{\texttt{chl}/$A$}{0.29}{0.21}{1.45} &
none\quad $0.02$ &
\surfacecell{\texttt{chm}/$A$}{0.12}{0.04}{<1} &
all\quad $0.31$ \\

155+254+334$^\circ$W &
\surfacecell{\texttt{chl}/$A$}{0.33}{0.21}{1.85} &
none\quad $0.02$ &
none\quad $0.06$ &
\surfacecell{\texttt{chl}/$A$}{0.25}{0.12}{<1} \\

94+155+254+334$^\circ$W &
\surfacecell{$A$}{0.30}{0.14}{1.08} &
\surfacecell{\texttt{chm}}{0.05}{0.02}{<1} &
\surfacecell{\texttt{chm}}{0.11}{0.03}{<1} &
\surfacecell{$A$}{0.28}{0.19}{<1} \\

\bottomrule
\end{tabular}
\label{tab:controlled_surface_u0_minus_p_g395h}
\end{table}

\phantomsection
\section{Spectral-morphology clustering and uncertainty}\label{app:morphologies}

For a selected SVD mode $m$, we compare the spectral shapes recovered from the 15 geometry stacks. For mean-centered, Euclidean-normalized spectra, $\widetilde{v}^{(m)}_i$, the distance between stacks $i$ and $j$ is
\begin{equation}
d_{ij}
=
\left[
2\left(
1-
\left|
\widetilde{v}_i^{(m)\mathsf T}
\widetilde{v}_j^{(m)}
\right|
\right)
\right]^{1/2}.
\label{eq:spectral_shape_distance}
\end{equation}
The absolute value makes the distance independent of the arbitrary signs of the SVD spectra. For $m=1$, the spectra compared are the leading residual spectra obtained after removal of the common reference component, as defined below.
Average-linkage hierarchical clustering is used to visualize the resulting
distance matrix, while the partition is determined independently using
partitioning around medoids
\citep[PAM;][]{rdusseeun1987clustering}. We evaluate
$k=2,\ldots,14$ using the mean silhouette width
\citep{rousseeuw1987silhouettes} and adopt the value of $k$ with the largest
median silhouette width across the bootstrap realizations. Each group is
represented by its medoid, the spectrum with the smallest summed distance to
the other group members.

For $m=1$, we compare spectral variations across geometry stacks after removing a common zeroth-order component. We define $v_\star^{(0)}$ as the zeroth principal spectrum obtained from the joint SVD of all four observing geometries. For geometry stack $i$, whose stacked spectral matrix is $X_i$, we form
\begin{equation}
\begin{aligned}
a_i &= X_i v_\star^{(0)}, \\
X_i^\perp &= X_i - a_i v_\star^{(0)\mathsf T},
\end{aligned}
\label{eq:morphology_common_v0}
\end{equation}
where $a_i$ contains the per-spaxel amplitudes of the common component and $X_i^\perp$ contains the residual spectra. We decompose $X_i^\perp$ and retain its leading right singular vector, $v_{\perp,i}^{(0)}$. This leading residual spectrum serves as the common-reference counterpart of the original first principal spectrum, $v_i^{(1)}$. We compare its mean-centered, Euclidean-normalized form across all 15 geometry stacks, including the individual views whose original first modes were excluded from isolated interpretation. These exclusions apply to the original first modes, while the residual-shape analysis uses the leading spectra recovered after removal of the common reference component.
In each realization, we recompute $v_\star^{(0)}$ from the perturbed four-geometry stack, remove its contribution from each perturbed geometry stack, and recover $v_{\perp,i}^{(0)}$. The perturbed residual spectra are aligned in sign with their unperturbed counterparts, mean-centered, and normalized before recomputing the spectral-shape distances, PAM partitions, and silhouette widths. Geometry stacks that share an observation use the same perturbation of that observation. The fraction of realizations in which the adopted number of clusters, $k$, maximizes the silhouette width measures the stability of the selected cluster count.

\subsection{Single-morphology null hypothesis}

We next test whether the differences among geometry stacks exceed those
expected if all shared one spectral shape. We estimate this common
shape, $\widetilde{v}^{(1)}_\star$, as the leading left singular vector
of the matrix whose columns are the 15 recovered
$\widetilde{v}^{(1)}$ spectra. This shape maximizes their total squared
alignment and is unchanged by the arbitrary polarity of any SVD mode.

The null ensemble must preserve the uncertainty of each recovered spectrum
while imposing the same underlying shape on all geometry stacks. Because
the normalized spectra lie on a unit sphere, their bootstrap variations are
represented as rotations on that sphere \citep{pennec2006intrinsic}.
For stack $i$ and realization $q$, we first express the displacement of
$\widetilde{v}^{(1,q)}_i$ from the observed
$\widetilde{v}^{(1)}_i$ as a tangent vector. We then transport this vector to
the common shape, $\widetilde{v}^{(1)}_\star$, and subtract its mean over
realizations. In the equations below, $\theta_i^{(q)}$ is the angular
displacement, $\xi_i^{(q)}$ its tangent-space representation,
$\eta_i^{(q)}$ is the same displacement transported to the common shape,
and $\delta_i^{(q)}$ its centered form:
\begin{equation}
\begin{aligned}
\theta_i^{(q)}
&=
\cos^{-1}
\left[
\widetilde{v}^{(1)\mathsf T}_i
\widetilde{v}^{(1,q)}_i
\right],
\\
\xi_i^{(q)}
&=
\frac{\theta_i^{(q)}}{\sin\theta_i^{(q)}}
\left[
\widetilde{v}^{(1,q)}_i
-
\cos\theta_i^{(q)}\,
\widetilde{v}^{(1)}_i
\right],
\\
\eta_i^{(q)}
&=
\xi_i^{(q)}
-
\frac{
\xi_i^{(q)\mathsf T}\widetilde{v}^{(1)}_\star
}{
1+
\widetilde{v}^{(1)\mathsf T}_i
\widetilde{v}^{(1)}_\star
}
\left(
\widetilde{v}^{(1)}_i
+
\widetilde{v}^{(1)}_\star
\right),
\\
\delta_i^{(q)}
&=
\eta_i^{(q)}
-
\left\langle
\eta_i^{(q)}
\right\rangle_q .
\end{aligned}
\label{eq:morphology_null_perturbation}
\end{equation}
The continuous limit is used when $\theta_i^{(q)}=0$. The resulting
$\delta_i^{(q)}$ retains the bootstrap uncertainty of each stack but describes fluctuations about the same common spectral shape. The centered
perturbations are mapped back to the unit sphere around the common shape,
\begin{equation}
\widetilde{v}^{(1,q)}_{i,0}
=
\cos\!\left(
\left\|\delta_i^{(q)}\right\|_2
\right)
\widetilde{v}^{(1)}_\star
+
\frac{
\sin\!\left(
\left\|\delta_i^{(q)}\right\|_2
\right)
}{
\left\|\delta_i^{(q)}\right\|_2
}
\delta_i^{(q)},
\label{eq:morphology_null_shape}
\end{equation}
using the continuous limit when $\|\delta_i^{(q)}\|_2=0$. Each null spectrum
is then mean-centered and normalized. Within realization $q$, stacks that
share an observation retain the same perturbation of that observation,
preserving the dependence between overlapping stacks.
We compare the observed spectral dispersion with that of the null ensemble
using the mean pairwise distance,
\begin{equation}
\begin{aligned}
D_{\rm obs}
&=
\frac{2}{M(M-1)}
\sum_{i<j} d_{ij},
\\
D^{(q)}_0
&=
\frac{2}{M(M-1)}
\sum_{i<j} d^{(q)}_{ij,0},
\\
p_{\rm morph}
&=
\frac{
1+\sum_q
\mathbb{I}
\left(
D^{(q)}_0 \geq D_{\rm obs}
\right)
}{
N_{\rm boot}+1
},
\\
Z_{\rm morph}
&=
\Phi^{-1}
\left(
1-p_{\rm morph}
\right),
\end{aligned}
\label{eq:morphology_null_test}
\end{equation}
where $M = 15$. This tests whether the observed differences among geometry stacks exceed those expected from their uncertainties under a single common shape. The PAM analysis then determines how the resolved morphologies are partitioned.

For the 4.25~$\mu$m CO$_2$ complex and the 3.1~$\mu$m H$_2$O Fresnel peak, the preference for three clusters over two is modest (Table~\ref{tab:v1_morphology_pam_summary}). We interpret the three-cluster partitions as descriptive refinements of the primary spectral divisions. For CO$_2$, the three groups separate the $254^\circ$W view alone, mixed stacks containing it, and stacks excluding it. For the Fresnel peak, they separate leading-only stacks, stacks containing the low-albedo $334^\circ$W view, and stacks containing $254^\circ$W but excluding $334^\circ$W. This further division suggests an additional albedo-related modulation of the Fresnel peak.

\begin{table}[h!]
\centering
\footnotesize
\setlength{\tabcolsep}{6pt}
\begin{tabular}{lccccl}
\toprule
Band & Adopted $k$ & $H(k\ne1)$ & $H(k=k_{\rm best})$ & Most distinct geometry stacks & $d_{\max}$ \\
\midrule
H$_2$O (2~$\mu$m) & $5$ & $>3\sigma$ & $>3\sigma$ (vs. $k=4$) & 153$^\circ$W -- 252$^\circ$W & $0.250$ \\
CO$_2$ (2.7~$\mu$m) & $3$ & $>3\sigma$ & $0.16\sigma$ (vs. $k=2$) & 153+252$^\circ$W -- 252+332$^\circ$W & $0.457$ \\
H$_2$O (3~$\mu$m) & $2$ & $>3\sigma$ & $>3\sigma$ (vs. $k=3$) & 92$^\circ$W -- 92+252$^\circ$W & $0.656$ \\
H$_2$O Fresnel & $3$ & $>3\sigma$ & $1.06\sigma$ (vs. $k=2$) & 94$^\circ$W -- 254$^\circ$W & $0.095$ \\
Continuum~I  & $2$ & $>3\sigma$ & $>3\sigma$ (vs. $k=3$) & 94$^\circ$W -- 254$^\circ$W & $0.211$ \\
Continuum~II  & $2$ & $>3\sigma$ & $>3\sigma$ (vs. $k=3$) & 94$^\circ$W -- 334$^\circ$W & $0.152$ \\
CO$_2$ (4.25~$\mu$m) & $3$ & $>3\sigma$ & $1.40\sigma$ (vs. $k=2$) & 94$^\circ$W -- 254$^\circ$W & $0.319$ \\
\bottomrule
\end{tabular}
\caption{Summary of the residual spectral-shape analysis after removal of the common four-geometry reference spectrum, $v_{\star}^{(0)}$. The corresponding surface-map associations of the original $u^{(1)}$ modes are reported in Tables~\ref{tab:controlled_surface_g235h} and~\ref{tab:controlled_surface_g395h}. For each band, $k$ maximizes the bootstrap-median mean silhouette width of the PAM partitions. The third column gives the significance with which the single-shape null hypothesis ($k=1$) is rejected using the mean pairwise projective shape distance. The fourth gives the two-sided paired-bootstrap significance of the adopted $k$ relative to the strongest competing partition, identified in parentheses. The final columns identify the geometry stacks with the largest observed projective distance, $d_{\max}$.}
\label{tab:v1_morphology_pam_summary}
\end{table}

\begin{table}[h!]
\centering
\footnotesize
\setlength{\tabcolsep}{6pt}
\begin{tabular}{lccccl}
\toprule
Band & Adopted $k$ & $H(k\ne1)$ & $H(k=k_{\rm best})$ & Most distinct geometry stacks & $d_{\max}$ \\
\midrule
H$_2$O (2~$\mu$m) & $2$ & $>3\sigma$ & $>3\sigma$ (vs. $k=3$) & 92$^\circ$W -- 252$^\circ$W & $0.365$ \\
CO$_2$ (2.7~$\mu$m) & $3$ & $>3\sigma$ & $1.26\sigma$ (vs. $k=2$) & 153$^\circ$W -- 332$^\circ$W & $0.127$ \\
H$_2$O (3~$\mu$m) & $3$ & $>3\sigma$ & $>3\sigma$ (vs. $k=4$) & 92$^\circ$W -- 332$^\circ$W & $0.270$ \\
H$_2$O Fresnel & $2$ & $>3\sigma$ & $>3\sigma$ (vs. $k=3$) & 94$^\circ$W -- 254$^\circ$W & $1.267$ \\
Continuum~I  & $2$ & $>3\sigma$ & $>3\sigma$ (vs. $k=4$) & 94$^\circ$W -- 254$^\circ$W & $0.063$ \\
Continuum~II  & $2$ & $>3\sigma$ & $>3\sigma$ (vs. $k=4$) & 94$^\circ$W -- 334$^\circ$W & $0.193$ \\
CO$_2$ (4.25~$\mu$m) & $2$ & $>3\sigma$ & $>3\sigma$ (vs. $k=4$) & 94$^\circ$W -- 254$^\circ$W & $0.312$ \\
\bottomrule
\end{tabular}
\caption{Summary of the paired $v^{(0)}$ shape and $u^{(0)}-P$ surface-process analysis. The corresponding surface-process associations are reported in Tables~\ref{tab:controlled_surface_u0_minus_p_g235h} and \ref{tab:controlled_surface_u0_minus_p_g395h}. For each band, $k$ maximizes the bootstrap-median mean silhouette width of the PAM partitions of the $v^{(0)}$ spectral shapes. The third column gives the significance with which the single-shape null hypothesis ($k=1$) is rejected using the mean pairwise projective shape distance. The fourth gives the two-sided paired-bootstrap significance of the adopted $k$ relative to the strongest competing partition, identified in parentheses. The final columns identify the geometry stacks with the largest observed projective distance, $d_{\max}$.}
\label{tab:v0_u0p_morphology_pam_summary}
\end{table}

\section{Regional associations of CO$_2$ absorption depth with thermal inertia}
\label{app:co2_thermal_associations}

We compare CO$_2$ absorption depths measured from the calibrated, rank-two SVD-filtered spectra with the best-fit thermal-inertia map \citep{howes2026thermal} in the $155^\circ$W observing geometry and the corresponding $153^\circ$W geometry for the 2.7~$\mu$m band. We extend the procedure in Appendix~\ref{app:process_map_projection} to the thermal-inertia map, using the optical PSF followed by detector-spaxel averaging. Thermal inertia, \texttt{chm}, \texttt{chl}, and Bond albedo are evaluated over the same thermal-map support. Requiring at least 80\% measured thermal-map coverage retains 31 spaxels for the 2.7~$\mu$m band and 29 for the 4.25~$\mu$m complex.

We apply the direct and partial correlation analysis in Eqs.~\ref{eq:controlled_univariate_fit} and~\ref{eq:controlled_residualization}, with absorption depth as the response and thermal inertia added to the mapped surface fields. We evaluate thermal inertia and mottled chaos separately, taking the other three fields as the control matrix, $\mathbf{Z}_T$, in each case. Table~\ref{tab:co2_thermal_chm_associations_155w} reports the direct $R^2$ and the partial $R^2$ in parentheses. At the observed point estimates, stronger absorption accompanies lower thermal inertia and greater mottled-chaos coverage in both the direct and partial correlations. We compare the partial $R^2$ values through the paired difference $\Delta R^2=R^2_{\mathrm{partial,thermal}}-R^2_{\mathrm{partial,chm}}$. Positive values indicate a stronger conditional association with thermal inertia, and negative values indicate a stronger conditional association with mottled chaos. The paired-bootstrap separation, $|Z_\Delta|$, follows Eq.~\ref{eq:controlled_bootstrap_significance} and assesses the difference between these associations, rather than either correlation against zero.

We use 5,000 realizations of the paired bootstrap described in Appendix~\ref{app:controlled_bootstrap}. For the absorption-depth response, the spectral perturbations in Eq.~\ref{eq:controlled_spectral_perturbation} are applied to the calibrated, SVD-filtered spectra before continuum rectification. Each realization repeats the continuum fit and rectification in Eq.~\ref{eq:rectified_reflectance} and remeasures the absorption extrema. Repeated occurrences of a spaxel retain the same spectral-noise realization. The spatial blocks follow Eq.~\ref{eq:controlled_bootstrap_blocks}, with effective PSF areas of 9.87 and 11.34 native spaxels for the 2.7~$\mu$m band and the 4.25~$\mu$m complex, respectively, giving three blocks sampled with replacement per realization. Absorption depths and all four surface fields share the same spatial resampling, and the control fits are recomputed in each realization.

Signed correlations and paired differences are assessed using the interval and separation criteria defined in Appendix~\ref{app:controlled_bootstrap}. The resulting uncertainties are conditional on the calibrated, rank-two SVD-filtered products, the adopted surface maps, navigation, and PSF, and the independent spectral-error model in Eq.~\ref{eq:controlled_spectral_perturbation}. The retained footprints span 3.14 and 2.56 nominal PSF-area equivalents for the 2.7~$\mu$m band and the 4.25~$\mu$m complex, respectively, limiting the independent spatial information available.

\begin{table}[h!]
\centering
\caption{Regional associations of CO$_2$ absorption depth with mottled chaos (\texttt{chm}) and thermal inertia. Direct associations describe each field separately. Conditional associations account for the other tested field, \texttt{chl}, and Bond albedo. At the observed point estimates, stronger absorption accompanies lower thermal inertia and greater \texttt{chm} coverage in both analyses. The final section compares the conditional associations through $\Delta R^2=R^2_{\mathrm{partial,thermal}}-R^2_{\mathrm{partial,chm}}$, calculated from the unrounded estimates. Positive values indicate a stronger association with thermal inertia, whereas negative values indicate a stronger association with \texttt{chm}. The paired-bootstrap separation, $|Z_\Delta|$ (Eq.~\ref{eq:controlled_bootstrap_significance}), assesses this difference rather than either correlation against zero.}
\begin{tabular}{lcc}
\toprule
& CO$_2$ (2.7~$\mu$m) & CO$_2$ (4.25~$\mu$m) \\
\midrule
Observing geometry & $153^\circ$W & $155^\circ$W \\
Retained spaxels & 31 & 29 \\
\midrule
\multicolumn{3}{l}{Direct associations ($R^2$)} \\
\addlinespace
Mottled chaos (\texttt{chm}) & $0.26$ & $0.29$ \\
Thermal inertia & $0.82$ & $0.93$ \\
\midrule
\multicolumn{3}{l}{Conditional associations (partial $R^2$)} \\
\addlinespace
Mottled chaos (\texttt{chm}) & $0.56$ & $0.70$ \\
Thermal inertia & $0.32$ & $0.85$ \\
\midrule
\multicolumn{3}{l}{Comparison of conditional associations} \\
\addlinespace
Difference, $\Delta R^2$ & $-0.24$ & $+0.16$ \\
Paired-bootstrap separation, $|Z_\Delta|$ & $<1\sigma$ & $1.57\sigma$ \\
\bottomrule
\end{tabular}
\label{tab:co2_thermal_chm_associations_155w}
\end{table}

\clearpage
\bibliography{sample}{}

\begin{thebibliography}{}
\expandafter\ifx\csname natexlab\endcsname\relax\def\natexlab#1{#1}\fi
\providecommand{\url}[1]{\href{#1}{#1}}
\providecommand{\dodoi}[1]{doi:~\href{http://doi.org/#1}{\nolinkurl{#1}}}
\providecommand{\doeprint}[1]{\href{http://ascl.net/#1}{\nolinkurl{http://ascl.net/#1}}}
\providecommand{\doarXiv}[1]{\href{https://arxiv.org/abs/#1}{\nolinkurl{https://arxiv.org/abs/#1}}}

\bibitem[{T.~M. Becker {et~al.}(2024)Becker, Zolotov, Gudipati, {et~al.}}]{becker2024exploring}
Becker, T.~M., Zolotov, M.~Y., Gudipati, M.~S., {et~al.} 2024, \bibinfo{title}{Exploring the Composition of {Europa} with the Upcoming {Europa Clipper} Mission,} Space Science Reviews, 220, 49, \dodoi{10.1007/s11214-024-01069-y}

\bibitem[{D.~L. Blaney {et~al.}(2024)Blaney, Hibbitts, Diniega, Davies, Clark, Green, Hedman, Langevin, Lunine, McCord, {et~al.}}]{blaney2024mapping}
Blaney, D.~L., Hibbitts, K., Diniega, S., {et~al.} 2024, \bibinfo{title}{The mapping imaging spectrometer for {E}uropa ({MISE}),} Space science reviews, 220, 80

\bibitem[{A. Bulik {et~al.}(2026)Bulik, Bariosco, Mates-Torres, Ugliengo, Furuya, Ceccarelli, \& Rimola}]{bulik2026fizzy}
Bulik, A., Bariosco, V., Mates-Torres, E., {et~al.} 2026, \bibinfo{title}{Fizzy water ice in space: {CO$_2$} adsorption, binding energies and its fate in a protoplanetary disk,} arXiv preprint arXiv:2605.13308

\bibitem[{R. Carlson {et~al.}(2005)Carlson, Anderson, Mehlman, \& Johnson}]{carlson2005distribution}
Carlson, R., Anderson, M., Mehlman, R., \& Johnson, R. 2005, \bibinfo{title}{Distribution of hydrate on {E}uropa: Further evidence for sulfuric acid hydrate,} Icarus, 177, 461

\bibitem[{R.~J. Cartwright {et~al.}(2025)Cartwright, Hibbits, Holler, Raut, Nordheim, Neveu, Protopapa, Glein, Leonard, Roth, {et~al.}}]{cartwright2025jwst}
Cartwright, R.~J., Hibbits, C.~A., Holler, B.~J., {et~al.} 2025, \bibinfo{title}{{JWST} Reveals Spectral Tracers of Recent Surface Modification on {E}uropa,} arXiv preprint arXiv:2504.05283

\bibitem[{T.~A. Cassidy {et~al.}(2013)Cassidy, Paranicas, Shirley, Dalton, Teolis, Johnson, Kamp, \& Hendrix}]{cassidy2013magnetospheric}
Cassidy, T.~A., Paranicas, C.~P., Shirley, J.~H., {et~al.} 2013, \bibinfo{title}{Magnetospheric Ion Sputtering and Water Ice Grain Size at {E}uropa,} Planetary and Space Science, 77, 64

\bibitem[{P.~R. Christensen {et~al.}(2024)Christensen, Spencer, Mehall, Patel, Anwar, Brick, Bowles, Farkas, Fisher, Gjellum, {et~al.}}]{christensen2024europa}
Christensen, P.~R., Spencer, J.~R., Mehall, G.~L., {et~al.} 2024, \bibinfo{title}{The {E}uropa thermal emission imaging system ({E-THEMIS}) investigation for the {Europa Clipper} mission,} Space Science Reviews, 220, 38

\bibitem[{C.~F. Chyba \& C.~B. Phillips(2002)Chyba \& Phillips}]{chyba2002europa}
Chyba, C.~F., \& Phillips, C.~B. 2002, \bibinfo{title}{{E}uropa as an Abode of Life,} Origins of Life and Evolution of the Biosphere, 32, 47

\bibitem[{R.~N. Clark(1981)Clark}]{clark1981water}
Clark, R.~N. 1981, \bibinfo{title}{Water frost and ice: The near-infrared spectral reflectance 0.65--2.5 {$\mu$m},} Journal of Geophysical Research: Solid Earth, 86, 3087

\bibitem[{J.~F. Cooper {et~al.}(2001)Cooper, Johnson, Mauk, Garrett, \& Gehrels}]{cooper2001energetic}
Cooper, J.~F., Johnson, R.~E., Mauk, B.~H., Garrett, H.~B., \& Gehrels, N. 2001, \bibinfo{title}{Energetic Ion and Electron Irradiation of the Icy {G}alilean Satellites,} Icarus, 149, 133

\bibitem[{G. Cruz-Mermy {et~al.}(2025)Cruz-Mermy, Schmidt, Andrieu, Cornet, \& Belgacem}]{mermy2025microphysics}
Cruz-Mermy, G., Schmidt, F., Andrieu, F., Cornet, T., \& Belgacem, I. 2025, \bibinfo{title}{Microphysics of {E}uropa's Surface Using {Galileo/NIMS},} Icarus, 116739

\bibitem[{J.~B. Dalton~III(2007)Dalton~III}]{dalton2007linear}
Dalton~III, J.~B. 2007, \bibinfo{title}{Linear mixture modeling of {E}uropa's non-ice material based on cryogenic laboratory spectroscopy,} Geophysical research letters, 34

\bibitem[{G. Filacchione {et~al.}(2019)Filacchione, Adriani, Mura, Tosi, Lunine, Raponi, Ciarniello, Grassi, Piccioni, Moriconi, {et~al.}}]{filacchione2019serendipitous}
Filacchione, G., Adriani, A., Mura, A., {et~al.} 2019, \bibinfo{title}{Serendipitous infrared observations of {E}uropa by {Juno/JIRAM},} Icarus, 328, 1

\bibitem[{{\'O}. G{\'a}lvez {et~al.}(2008)G{\'a}lvez, Mat{\'e}, Herrero, \& Escribano}]{galvez2008trapping}
G{\'a}lvez, {\'O}., Mat{\'e}, B., Herrero, V.~J., \& Escribano, R. 2008, \bibinfo{title}{Trapping and adsorption of {CO$_2$} in amorphous ice: A {FTIR} study,} Icarus, 197, 599

\bibitem[{C. Goldberg {et~al.}(2025)Goldberg, Trumbo, Brown, Davis, \& Loeffler}]{goldberg2025investigating}
Goldberg, C., Trumbo, S., Brown, M., Davis, R., \& Loeffler, M. 2025, Investigating the Origin and State of {E}uropa’s {CO$_2$} with Global Observations from {JWST}, Tech. rep., Copernicus Meetings

\bibitem[{G.~B. Hansen \& T.~B. McCord(2004)Hansen \& McCord}]{hansen2004amorphous}
Hansen, G.~B., \& McCord, T.~B. 2004, \bibinfo{title}{Amorphous and crystalline ice on the Galilean satellites: A balance between thermal and radiolytic processes,} Journal of Geophysical Research: Planets, 109

\bibitem[{B. Hapke(2008)Hapke}]{hapke2008bidirectional}
Hapke, B. 2008, \bibinfo{title}{Bidirectional reflectance spectroscopy: 6. Effects of porosity,} Icarus, 195, 918

\bibitem[{B. Hapke(2012)Hapke}]{hapke2012theory}
Hapke, B. 2012, Theory of reflectance and emittance spectroscopy (Cambridge university press)

\bibitem[{T. Hayes \& S. Li(2025)Hayes \& Li}]{hayes2025insights}
Hayes, T., \& Li, S. 2025, \bibinfo{title}{Insights for hydrated sulfuric acid on {E}uropa's surface from a combined orbital--experimental approach.,} Icarus, 434, 116543

\bibitem[{T. Hayes \& S. Li(2026)Hayes \& Li}]{hayes2026experimental}
Hayes, T., \& Li, S. 2026, \bibinfo{title}{Experimental constraints on the abundance and speciation of darkening agents on the surfaces of the icy {G}alilean moons,} Icarus, 117320

\bibitem[{J. He {et~al.}(2018)He, Emtiaz, Boogert, \& Vidali}]{he201812co2}
He, J., Emtiaz, S., Boogert, A., \& Vidali, G. 2018, \bibinfo{title}{The $^{12}${CO$_2$} and $^{13}${CO$_2$} absorption bands as tracers of the thermal history of interstellar icy grain mantles,} The Astrophysical Journal, 869, 41

\bibitem[{J. He {et~al.}(2017)He, Emtiaz, \& Vidali}]{he2017diffusion}
He, J., Emtiaz, S.~M., \& Vidali, G. 2017, \bibinfo{title}{Diffusion and clustering of carbon dioxide on non-porous amorphous solid water,} The Astrophysical Journal, 837, 65

\bibitem[{S.~E. Howes {et~al.}(2026)Howes, Howett, Lyster, Lange, \& Piqueux}]{howes2026thermal}
Howes, S.~E., Howett, C., Lyster, D., Lange, L., \& Piqueux, S. 2026, \bibinfo{title}{Thermal Inertia and Bolometric {B}ond Albedo Measurements of {E}uropa’s Surface using {G}alileo {PPR},} Monthly Notices of the Royal Astronomical Society, stag1507

\bibitem[{O.~R.~T. King {et~al.}(2023)King, Fletcher, Harkett, Roman, \& Melin}]{king2023custom}
King, O. R.~T., Fletcher, L.~N., Harkett, J., Roman, M.~T., \& Melin, H. 2023, \bibinfo{title}{Custom {JWST} {{NIRSpec}}/{IFU} and {MIRI}/{MRS} data reduction pipelines for solar system targets,} Research Notes of the AAS, 7, 223

\bibitem[{L. Lange {et~al.}(2026)Lange, Piqueux, Hayne, Mergny, Gall, Schmidt, Rathbun, Spencer, Sorli, Howes, {et~al.}}]{lange2026thermophysical}
Lange, L., Piqueux, S., Hayne, P.~O., {et~al.} 2026, \bibinfo{title}{Thermophysical Properties of {E}uropa's Surface Constrained by {G}alileo Photopolarimeter-Radiometer Temperature Measurements,} arXiv preprint arXiv:2604.14374

\bibitem[{E.~J. Leonard {et~al.}(2024)Leonard, Patthoff, \& Senske}]{leonard2024global}
Leonard, E.~J., Patthoff, D.~A., \& Senske, D.~A. 2024, Global geologic map of {E}uropa, Tech. rep., US Geological Survey

\bibitem[{N. Ligier {et~al.}(2016)Ligier, Poulet, Carter, Brunetto, \& Gourgeot}]{ligier2016vlt}
Ligier, N., Poulet, F., Carter, J., Brunetto, R., \& Gourgeot, F. 2016, \bibinfo{title}{{VLT}/{SINFONI} observations of {E}uropa: New insights into the surface composition,} The Astronomical Journal, 151, 163

\bibitem[{R. Mastrapa {et~al.}(2009)Mastrapa, Sandford, Roush, Cruikshank, \& Dalle~Ore}]{mastrapa2009optical}
Mastrapa, R., Sandford, S., Roush, T., Cruikshank, D., \& Dalle~Ore, C. 2009, \bibinfo{title}{{O}ptical constants of amorphous and crystalline {H$_2$O}-ice: 2.5--22 $\mu$m (4000--455 cm$^{-1}$) optical constants of {H$_2$O}-ice,} The Astrophysical Journal, 701, 1347

\bibitem[{C. Mergny {et~al.}(2025{\natexlab{a}})Mergny, Schmidt, Andrieu, \& Belgacem}]{mergny2025bond}
Mergny, C., Schmidt, F., Andrieu, F., \& Belgacem, I. 2025{\natexlab{a}}, \bibinfo{title}{A {B}ond albedo map of {E}uropa,} Astronomy \& Astrophysics, 693, L21

\bibitem[{C. Mergny {et~al.}(2025{\natexlab{b}})Mergny, Schmidt, \& Keil}]{mergny2025blinking}
Mergny, C., Schmidt, F., \& Keil, F. 2025{\natexlab{b}}, \bibinfo{title}{The blinking crystallinity of {E}uropa: A competition between irradiation and thermal alteration,} Icarus, 116700

\bibitem[{A. Moingeon {et~al.}(2026)Moingeon, Quirico, Poch, Faure, Boduch, Domaracka, Rothard, Schmitt, Toulemonde, Rangama, {et~al.}}]{moingeon2026reappraisal}
Moingeon, A., Quirico, E., Poch, O., {et~al.} 2026, \bibinfo{title}{A reappraisal of the amorphization kinetics of water ice: Combined experimental and numerical investigations and amorphization cross-sections in the 90--120 {K} range,} Icarus, 116995

\bibitem[{F. Nimmo \& M. Manga(2009)Nimmo \& Manga}]{nimmo2009geodynamics}
Nimmo, F., \& Manga, M. 2009, \bibinfo{title}{Geodynamics of {E}uropa’s icy shell,} Europa, 381

\bibitem[{T.~A. Nordheim {et~al.}(2018)Nordheim, Hand, \& Paranicas}]{nordheim2018preservation}
Nordheim, T.~A., Hand, K.~P., \& Paranicas, C. 2018, \bibinfo{title}{Preservation of potential biosignatures in the shallow subsurface of {E}uropa,} Nature Astronomy, 2, 673

\bibitem[{R. Ottersberg {et~al.}(2025)Ottersberg, Pommerol, St{\"o}ckli, Obersnel, Galli, Murk, Wurz, \& Thomas}]{ottersberg2025evolution}
Ottersberg, R., Pommerol, A., St{\"o}ckli, L.~L., {et~al.} 2025, \bibinfo{title}{Evolution of granular salty ice analogs for {E}uropa: Sublimation and irradiation,} Icarus, 439, 116590

\bibitem[{A. Pandya {et~al.}(2026)Pandya, Chandra, \& Brown}]{pandya2026formation}
Pandya, A., Chandra, S., \& Brown, M.~E. 2026, \bibinfo{title}{Formation and Trapping of {CO$_2$} from Cryogenic Irradiation of Carbonate,} The Planetary Science Journal, 7, 93

\bibitem[{R.~T. Pappalardo \& A.~C. Barr(2004)Pappalardo \& Barr}]{pappalardo2004origin}
Pappalardo, R.~T., \& Barr, A.~C. 2004, \bibinfo{title}{The Origin of Domes on {E}uropa: The Role of Thermally Induced Compositional Diapirism,} Geophysical Research Letters, 31

\bibitem[{C. Paranicas {et~al.}(2009)Paranicas, Cooper, Garrett, Johnson, \& Sturner}]{paranicas2009europa}
Paranicas, C., Cooper, J., Garrett, H., Johnson, R., \& Sturner, S. 2009, \bibinfo{title}{{E}uropa’s radiation environment and its effects on the surface,} {E}uropa, 529

\bibitem[{A.~A. Pavlov {et~al.}(2024)Pavlov, McLain, Glavin, Elsila, Dworkin, House, \& Zhang}]{pavlov2024radiolytic}
Pavlov, A.~A., McLain, H., Glavin, D.~P., {et~al.} 2024, \bibinfo{title}{Radiolytic Effects on Biological and Abiotic Amino Acids in Shallow Subsurface Ices on {E}uropa and {E}nceladus,} Astrobiology, 24, 698

\bibitem[{X. Pennec(2006)Pennec}]{pennec2006intrinsic}
Pennec, X. 2006, \bibinfo{title}{Intrinsic statistics on Riemannian manifolds: Basic tools for geometric measurements,} Journal of Mathematical Imaging and Vision, 25, 127

\bibitem[{B.~J. Rauscher(2024)Rauscher}]{rauscher2024nsclean}
Rauscher, B.~J. 2024, \bibinfo{title}{NSClean: an algorithm for removing correlated noise from {JWST} {NIRSpec} images,} Publications of the Astronomical Society of the Pacific, 136, 015001

\bibitem[{L. Rousseeuw \& P. Kaufman(1987)Rousseeuw \& Kaufman}]{rdusseeun1987clustering}
Rousseeuw, L., \& Kaufman, P. 1987, \bibinfo{title}{Clustering by means of medoids,} in Proceedings of the statistical data analysis based on the L1 norm conference, neuchatel, switzerland, Vol.~31, 28

\bibitem[{P.~J. Rousseeuw(1987)Rousseeuw}]{rousseeuw1987silhouettes}
Rousseeuw, P.~J. 1987, \bibinfo{title}{{S}ilhouettes: a graphical aid to the interpretation and validation of cluster analysis,} Journal of computational and applied mathematics, 20, 53

\bibitem[{L. Schiltz {et~al.}(2024)Schiltz, Escribano, Caro, Cazaux, del Burgo~Olivares, Carrascosa, Boszhuizen, D{\'\i}az, Chen, Giuliano, {et~al.}}]{schiltz2024characterization}
Schiltz, L., Escribano, B., Caro, G.~M., {et~al.} 2024, \bibinfo{title}{Characterization of carbon dioxide on {G}anymede and {E}uropa supported by experiments: Effects of temperature, porosity, and mixing with water,} Astronomy \& Astrophysics, 688, A155

\bibitem[{K.~C. Sorli {et~al.}(2026)Sorli, Hayne, Lange, \& Piqueux}]{sorli2026thermal}
Sorli, K.~C., Hayne, P.~O., Lange, L., \& Piqueux, S. 2026, \bibinfo{title}{Thermal segregation and reddening in {E}uropa's double ridges,} Journal of Geophysical Research: Planets, 131, e2025JE009408

\bibitem[{K. Stephan {et~al.}(2021)Stephan, Ciarniello, Poch, Schmitt, Haack, \& Raponi}]{stephan2021vis}
Stephan, K., Ciarniello, M., Poch, O., {et~al.} 2021, \bibinfo{title}{{VIS-NIR/SWIR} spectral properties of {H$_2$O} ice depending on particle size and surface temperature,} Minerals, 11, 1328

\bibitem[{A.~E. Thelen {et~al.}(2024)Thelen, de~Kleer, Camarca, Akins, Gurwell, Butler, \& de~Pater}]{thelen2024subsurface}
Thelen, A.~E., de~Kleer, K., Camarca, M., {et~al.} 2024, \bibinfo{title}{Subsurface Thermophysical Properties of {E}uropa’s Leading and Trailing Hemispheres as Revealed by {ALMA},} Planetary Science Journal, 5, 56

\bibitem[{S.~K. Trumbo \& M.~E. Brown(2023)Trumbo \& Brown}]{trumbo2023distribution}
Trumbo, S.~K., \& Brown, M.~E. 2023, \bibinfo{title}{The Distribution of {CO$_2$} on {E}uropa Indicates an Internal Source of Carbon,} Science, 381, 1308

\bibitem[{S.~K. Trumbo {et~al.}(2019)Trumbo, Brown, \& Hand}]{trumbo2019sodium}
Trumbo, S.~K., Brown, M.~E., \& Hand, K.~P. 2019, \bibinfo{title}{Sodium chloride on the surface of {E}uropa,} Science Advances, 5, eaaw7123

\bibitem[{E. Turtle {et~al.}(2024)Turtle, McEwen, Patterson, Ernst, Elder, Slack, Hawkins, McDermott, Meyer, DeMajistre, {et~al.}}]{turtle2024europa}
Turtle, E., McEwen, A., Patterson, G., {et~al.} 2024, \bibinfo{title}{The {E}uropa imaging system ({EIS}) investigation,} Space Science Reviews, 220, 91

\bibitem[{G.~L. Villanueva {et~al.}(2018)Villanueva, Smith, Protopapa, Faggi, \& Mandell}]{villanueva2018planetary}
Villanueva, G.~L., Smith, M.~D., Protopapa, S., Faggi, S., \& Mandell, A.~M. 2018, \bibinfo{title}{{P}lanetary {S}pectrum {G}enerator: An accurate online radiative transfer suite for atmospheres, comets, small bodies and exoplanets,} Journal of Quantitative Spectroscopy and Radiative Transfer, 217, 86

\bibitem[{G.~L. Villanueva {et~al.}(2023)Villanueva, Hammel, Milam, Faggi, Kofman, Roth, Hand, Paganini, Stansberry, Spencer, {et~al.}}]{villanueva2023endogenous}
Villanueva, G.~L., Hammel, H.~B., Milam, S.~N., {et~al.} 2023, \bibinfo{title}{Endogenous {CO$_2$} Ice Mixture on the Surface of {E}uropa and No Detection of Plume Activity,} Science, 381, 1305

\bibitem[{D.~W. White {et~al.}(2012)White, Mastrapa, \& Sandford}]{white2012laboratory}
White, D.~W., Mastrapa, R.~M., \& Sandford, S.~A. 2012, \bibinfo{title}{Laboratory spectra of {CO$_2$} vibrational modes in planetary ice analogs,} Icarus, 221, 1032

\bibitem[{P. Wu {et~al.}(2024)Wu, Trumbo, Brown, \& de~Kleer}]{wu2024europa}
Wu, P., Trumbo, S.~K., Brown, M.~E., \& de~Kleer, K. 2024, \bibinfo{title}{{E}uropa’s {H$_2$O$_2$}: Temperature Insensitivity and a Correlation with {CO$_2$},} The Planetary Science Journal, 5, 220

\bibitem[{G. Yoffe {et~al.}(2025)Yoffe, Duer-Milner, Nordheim, Halevy, \& Kaspi}]{yoffe2025fluorescent}
Yoffe, G., Duer-Milner, K., Nordheim, T.~A., Halevy, I., \& Kaspi, Y. 2025, \bibinfo{title}{Fluorescent Biomolecules Detectable in Near-Surface Ice on {E}uropa,} Astrobiology

\bibitem[{G. Yoffe {et~al.}(2026)Yoffe, Pienaar, Kyriakou, Emfietzoglou, Incerti, Tran, \& Kaspi}]{yoffe2026geant4}
Yoffe, G., Pienaar, J., Kyriakou, I., {et~al.} 2026, \bibinfo{title}{Geant4-{I}cyMoons: Simulating Electron Interaction Physics in Irradiated Astrophysical Ices,} The Astrophysical Journal Supplement Series, 284, 80

\bibitem[{G. Yoffe \& S. Shahaf(2026)Yoffe \& Shahaf}]{yoffe2026spectral}
Yoffe, G., \& Shahaf, S. 2026, \bibinfo{title}{Spectral decomposition reveals surface processes on {E}uropa,} The Astrophysical Journal, 1001, 4

\bibitem[{M.~Y. Zolotov \& E.~L. Shock(2001)Zolotov \& Shock}]{zolotov2001composition}
Zolotov, M.~Y., \& Shock, E.~L. 2001, \bibinfo{title}{Composition and stability of salts on the surface of {E}uropa and their oceanic origin,} Journal of Geophysical Research: Planets, 106, 32815

\end{thebibliography}
\bibliographystyle{aasjournalv7}

\end{document}